\documentclass{article}
\usepackage[T1]{fontenc}
\usepackage{iclr2027_conference,times}
\usepackage{amsmath,amssymb,amsthm,booktabs,graphicx,tabularx}
\usepackage{tikz}
\usetikzlibrary{arrows.meta,positioning,calc,patterns}
\usepackage{hyperref,url,xcolor}

\hypersetup{hidelinks}
\newtheorem{proposition}{Proposition}

\newcommand{\State}{\mathcal S}
\newcommand{\E}{\mathbb E}
\newcommand{\dd}{\mathrm d}
\title{Coarse-Grained Dynamics and Scaling Laws\\of Multi-Agent Collective AutoResearch}
\iclrfinalcopy
\author{Hanchun Wang\\
  Department of Applied Mathematics and Theoretical Physics, University of Cambridge\\
  \href{mailto:hw660@cam.ac.uk}{\texttt{hw660@cam.ac.uk}}}
\hypersetup{pdfauthor={Hanchun Wang}}
\begin{document}
\maketitle
\lhead{Preprint.}
\suppressfloats[t] %

\begin{abstract}
In multi-agent autonomous research, multiple agents interact through a shared record of verified results, yet their collective behavior has received little theoretical study. We adopt a statistical physics approach to modeling collective AutoResearch as a many-body stochastic growth process on a knowledge hypergraph and deriving its coarse-grained dynamics. Our coarse-graining procedure first models individual reasoning trajectories through a phase-type distribution of action duration and outcome, then identifies collective variables on the hypergraph and derives their coupled dynamical equations. When internal phase occupancies relax fast, these equations reduce to a master equation on the shared record, corresponding physically to a growing catalytic reaction network. From this theory, we derive scaling laws relating knowledge growth and completion time to single-agent behavior in a group of \(N\) agents. We establish conditions for linear speedup, predict the group size at which competition emerges, and show that a short-time success probability proportional to $t^n$ yields a growth rate scaling as $N^{1/n}$ in the crowding limit. When agents continually pose new questions, we identify the threshold below which the question pool remains bounded. We conduct experiments with up to 256 language-model agents and validate the predictions of our theory for collective behavior, with parameters calibrated solely on single-agent data. 

\end{abstract}

\begin{figure}[t]
\centering
\begin{tikzpicture}[>={Stealth[length=3.2pt,width=2.5pt]},line cap=round,line join=round,
  est/.style={circle,draw=black,line width=.5pt,fill=white,inner sep=0pt,minimum size=\ns},
  que/.style={circle,draw=black,line width=.5pt,densely dashed,fill=white,inner sep=0pt,minimum size=\ns},
  ref/.style={circle,draw=black,line width=.5pt,fill=white,inner sep=0pt,minimum size=\ns},
  halo/.style={circle,fill=black!18,inner sep=0pt},
  pe/.style={fill=black!8,draw=black,line width=\pw},
  pc/.style={fill=none,draw=black,line width=\pw},
  pf/.style={fill=white,draw=black,line width=.45pt,densely dashed},
  dep/.style={line width=.3pt,black},
  hd/.style={line width=.4pt,->},
  big/.style={line width=.6pt,->},
  ag/.style={circle,fill=black,inner sep=0pt,minimum size=1.4mm},
  frame/.style={line width=.4pt,black!60},
  zoom/.style={line width=.3pt,black!50},
  mesh/.style={line width=.15pt},
  lab/.style={font=\scriptsize,inner sep=1pt},
  ttl/.style={font=\small,anchor=base west,inner sep=0pt}]
\def\coords{%
 \coordinate (A) at (11.5,5.4); \coordinate (D) at (10.7,4.6); \coordinate (G) at (10.5,6.0);
 \coordinate (p1) at (12.4,6.2); \coordinate (p2) at (12.5,4.7); \coordinate (p3) at (13.4,5.6);
 \coordinate (p4) at (13.5,4.3); \coordinate (p5) at (14.4,5.0); \coordinate (p6) at (14.3,6.3);
 \coordinate (s1) at (9.0,6.2); \coordinate (s2) at (9.0,5.0); \coordinate (v) at (8.0,5.6); \coordinate (c) at (7.4,4.6);
 \coordinate (q1) at (7.5,6.5); \coordinate (q2) at (7.9,3.7); \coordinate (q3) at (6.6,4.3);
 \coordinate (q4) at (6.6,3.5); \coordinate (q5) at (6.8,7.0);
 \coordinate (x1) at (10.9,7.0); \coordinate (r1) at (11.3,3.6);}
\def\head#1#2{\draw[hd] ($(#2)!\hb!(#1)$)--($(#2)!\ha!(#1)$);}
\def\crossat#1{\draw[line width=.5pt] ($(#1)+(-\cs,-\cs)$)--($(#1)+(\cs,\cs)$) ($(#1)+(-\cs,\cs)$)--($(#1)+(\cs,-\cs)$);}
\def\headx#1#2{\draw[line width=.4pt] ($(#2)!\xb!(#1)$)--($(#2)!\xm!(#1)$); \path ($(#2)!\xa!(#1)$) coordinate (xc); \crossat{xc}}
\def\tri#1#2#3#4{\draw[#1] (#2)--(#3)--(#4)--cycle; \head{barycentric cs:#2=1,#3=1,#4=1}{#4}}
\def\quad#1#2#3#4#5{\draw[#1] (#2)--(#3)--(#4)--(#5)--cycle; \head{barycentric cs:#2=1,#3=1,#4=1,#5=1}{#5}}
\def\patchT#1{\draw[dep] (s1)--(q1) (c)--(q2) (c)--(q3);
 \tri{#1}{s1}{s2}{v} \tri{#1}{s2}{v}{c}
 \draw[pf] (v)--(c)--(q1)--cycle; \headx{barycentric cs:v=1,c=1,q1=1}{q1}}
\def\patchTp#1{\draw[dep] (q1)--(q5); \tri{#1}{s1}{v}{q1} \tri{#1}{c}{s2}{q2} \tri{#1}{c}{q2}{q4}}
\def\restT#1{\draw[dep] (G)--(x1);
 \tri{#1}{A}{D}{G} \tri{#1}{D}{G}{s2} \tri{#1}{G}{s2}{s1} \tri{#1}{A}{D}{r1}}
\def\px{6.0}\def\py{3.1}\def\prw{3.45}\def\prh{4.3}
\def\sizeL{\def\ns{2.6mm}\def\pw{.6pt}\def\ha{.26cm}\def\hb{.58cm}\def\cs{.07cm}\def\xa{.32cm}\def\xm{.42cm}\def\xb{.62cm}}

\draw[frame] (0,4.0cm)--(6.2cm,4.0cm); \node[lab,anchor=south] at (3.1cm,4.03cm) {microscopic: $N$ agents interacting on the knowledge hypergraph};
\draw[frame] (7.5cm,4.0cm)--(13.4cm,4.0cm); \node[lab,anchor=south] at (10.45cm,4.03cm) {coarse-grained: evolution equation of the knowledge hypergraph};
\node[ttl] at (0,3.6cm) {(a)\enspace Time $t$};
\begin{scope}
\sizeL
\draw[frame] (0,0) rectangle (2.7cm,3.35cm); \clip (0,0) rectangle (2.7cm,3.35cm);
\begin{scope}[x=.78cm,y=.78cm,shift={(-\px,-\py)}]
\coords \restT{pe}\patchT{pe}
\foreach \n in {s1,s2,v,c,D,G}{\node[est] at (\n) {};}
\foreach \n in {q1,q2,q3}{\node[que] at (\n) {};}
\node[ag] at ($(q1)+(100:.3)$) {};
\node[ag] at ($(q2)+(-30:.3)$) {}; \node[ag] at ($(q2)+(-90:.3)$) {};
\node[lab,anchor=east] at ($(q1)+(-.14,-.02)$) {$q_1$};
\node[lab,anchor=east] at ($(q2)+(-.15,0)$) {$q_2$};
\node[lab,anchor=north] at ($(q3)+(0,-.15)$) {$q_3$};
\end{scope}
\end{scope}
\draw[big] (2.85cm,1.68cm)--(3.35cm,1.68cm); \node[lab,anchor=south] at (3.1cm,1.73cm) {$t\to t'$};

\node[ttl] at (3.5cm,3.6cm) {(b)\enspace Time $t'$};
\begin{scope}[shift={(3.5cm,0)}]
\sizeL
\coordinate (fa) at (2.7cm,3.35cm); \coordinate (fb) at (2.7cm,0);
\draw[frame] (0,0) rectangle (2.7cm,3.35cm); \clip (0,0) rectangle (2.7cm,3.35cm);
\begin{scope}[x=.78cm,y=.78cm,shift={(-\px,-\py)}]
\coords \restT{pe}\patchT{pe}\patchTp{pe}
\foreach \n in {s1,s2,v,c,q1,q2,D,G}{\node[est] at (\n) {};}
\foreach \n in {q3,q5}{\node[que] at (\n) {};} \node[ref] at (q4) {}; \crossat{q4}
\node[ag] at ($(q5)+(30:.3)$) {}; \node[ag] at ($(q5)+(90:.3)$) {}; \node[ag] at ($(q5)+(150:.3)$) {};
\node[lab,anchor=south east] at ($(q1)+(-.08,.12)$) {$q_1$};
\node[lab,anchor=west] at ($(q2)+(.15,0)$) {$q_2$};
\node[lab,anchor=north] at ($(q3)+(0,-.15)$) {$q_3$};
\node[lab,anchor=east] at ($(q4)+(-.14,0)$) {$q_4$};
\node[lab,anchor=east] at ($(q5)+(-.16,-.02)$) {$q_5$};
\end{scope}
\end{scope}

\node[ttl] at (7.5cm,3.6cm) {(c)\enspace $N\gg1$: the whole hypergraph};
\begin{scope}[shift={(7.5cm,-.7cm)},x=.42cm,y=.42cm]
\def\ns{1.3mm}\def\pw{.4pt}\def\ha{.09cm}\def\hb{.22cm}\def\cs{.03cm}\def\xa{.11cm}\def\xm{.15cm}\def\xb{.25cm}\def\mr{.3mm}
\begin{scope}[shift={(-6.0,0)}]
\coords
\input{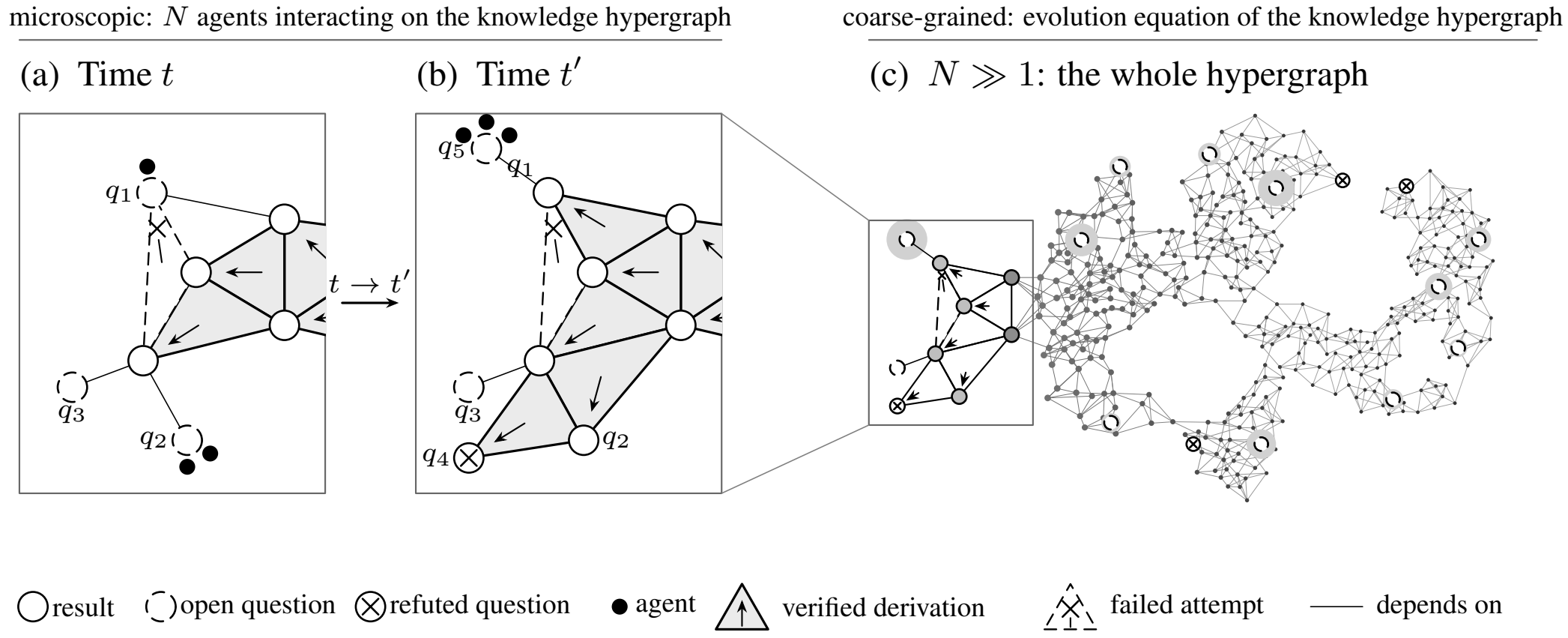}
\node[halo,minimum size=3.6mm] at (q5) {};
\patchT{pc}\patchTp{pc}
\foreach \n in {s2,s1}{\node[est,fill=black!45] at (\n) {};}
\foreach \n in {v,c,q1,q2}{\node[est,fill=black!25] at (\n) {};}
\foreach \n in {q3,q5}{\node[que] at (\n) {};}
\node[ref] at (q4) {}; \crossat{q4}
\draw[frame] (\px,\py) rectangle (\px+\prw,\py+\prh);
\coordinate (za) at (\px,\py+\prh); \coordinate (zb) at (\px,\py);
\end{scope}
\end{scope}
\draw[zoom] (fa)--(za) (fb)--(zb);

\begin{scope}[x=1cm,y=1cm,yshift=-1.0cm]
\def\ns{2.6mm}\def\cs{.07cm}
\node[est] at (.12,0) {}; \node[lab,anchor=west] at (.25,0) {result};
\node[que] at (1.25,0) {}; \node[lab,anchor=west] at (1.38,0) {open question};
\node[ref] at (3.1,0) {}; \crossat{3.1,0} \node[lab,anchor=west] at (3.23,0) {refuted question};
\node[ag] at (5.3,0) {}; \node[lab,anchor=west] at (5.4,0) {agent};
\draw[fill=black!8,draw=black,line width=.6pt] (6.15,-.2)--(6.61,-.2)--(6.38,.2)--cycle; \draw[hd] (6.38,-.17)--(6.38,.06);
\node[lab,anchor=west] at (6.69,0) {verified derivation};
\draw[pf] (9.05,-.2)--(9.51,-.2)--(9.28,.2)--cycle; \draw[line width=.4pt] (9.28,-.18)--(9.28,-.1); \crossat{9.28,-.02}
\node[lab,anchor=west] at (9.59,0) {failed attempt};
\draw[dep] (11.4,0)--(11.86,0); \node[lab,anchor=west] at (11.94,0) {depends on};
\end{scope}
\end{tikzpicture}
\caption{The knowledge hypergraph and its coarse-grained description. (a)~A patch at time $t$ with $N$ agents: arrows point to derived results, lines link open questions to the results from which they were posed, and dots mark agents researching questions. One attempt on $q_1$ has failed; no agent works on $q_3$. (b)~The same patch at $t'>t$: $q_1$ and $q_2$ are established, $q_4$ is posed and refuted, $q_5$ is posed, and the agents have moved on. (c)~The full hypergraph for $N\gg1$ with patch~(b) boxed; outside the box, only nodes and edges are shown. Coarse-graining averages over agents and replaces them with collective variables on the hypergraph (shown as shading and halos) that set the rate at which each question is established (Section~\ref{sec:fieldequations}).}
\label{fig:workflow}
\end{figure}

\section{Introduction}
\label{sec:intro}

Autonomous research (AutoResearch) is expanding from individual AI agents \citep{lu2026,gottweis2026} to collective AutoResearch, where many interacting agents contribute to a shared record of verified results \citep{bianchi2026einsteinarena,zhang2026agora,paglieri2026swarm}, and understanding their collective behavior requires a theoretical foundation. In this work, we develop a statistical physics approach to model and analyze collective AutoResearch. Each agent continually adds to the shared record, and the accumulated knowledge in turn shapes how every agent acts. As the number of agents grows, collective phenomena emerge at the system level that can hardly be deduced from a single agent alone, making the system a many-body problem suited to statistical physics. Drawing on the foundation setting in philosophy of science (Appendix~\ref{app:setting}), we construct a general multi-agent microscopic physical model describing how interacting agents act on a knowledge hypergraph and drive its growth (Figure~\ref{fig:workflow}; Section~\ref{sec:model}).

To address the central difficulty of understanding how large-scale collective behavior emerges from an ensemble of individual actions and interactions, we use a coarse-graining procedure from statistical physics to bridge the microscopic and macroscopic scales. Coarse-graining identifies a set of collective variables and derives effective equations for their evolution \citep{zwanzig1961,mori1965}. A good coarse-graining discards microscopic detail while preserving its effects on the quantities we wish to predict. A poor coarse-graining either drops essential dynamics, leading to inaccurate predictions, or retains excessive microscopic detail that is hard to transfer across agents or scales. For collective AutoResearch, we construct a two-step coarse-graining (Sections~\ref{sec:model} and~\ref{sec:identification}). First, we represent each agent's action by transitions among a few internal phases, giving a phase-type distribution for the duration and outcome of the action \citep{bladt2017}. Second, we average over $N$ agents to derive effective equations for the growth of the shared record.

This coarse-graining builds on two physical insights. First, agents interact through the shared record, so for given inputs an agent's internal behavior can be described by the joint distribution of its action duration and outcome. We approximate this distribution by a continuous-time Markov chain with auxiliary internal phases. Second, at the collective level, the rate of producing new results depends on how many agents are working on each question and how far their research has progressed. Because agents researching the same question in the same phase contribute identically to this rate, collective activity can be characterized by the agent occupancies across internal phases. We thus identify two sets of collective variables describing the state of accumulated knowledge and the distribution of ongoing research activity. The former is given by the state of the shared record, and the latter by the mean number of agents in each phase for each question class. We derive coupled dynamical equations for their evolution. The phase occupancies determine the rate at which new results appear, while changes in the shared record redistribute research activity across questions. Eliminating the phase occupancies generally introduces a memory of when attempts began. When these occupancies relax sufficiently fast, we obtain a zeroth-order master equation for the evolution of the shared record alone. Physically, this dynamics corresponds to a purely growing catalytic reaction network \citep{hordijk2004}, in which established results enable subsequent derivations without being consumed. We further derive the first-order response of the knowledge growth rate to weak coordination mechanisms (Section~\ref{sec:identification}).

We use these coarse-grained equations to derive scaling laws for collective AutoResearch \mbox{(Section~\ref{sec:scaling})}. In the \emph{fixed-pool regime}, where agents pose no new questions, we establish the conditions for linear speedup and estimate the group size at which competition becomes significant. To see how crowding changes the scaling, suppose $N$ agents simultaneously begin independent attempts to solve the same question. Let $F(t)$ be the probability that a single attempt succeeds by time $t$. The first success typically occurs when the expected number of successes, $NF(t)$, is of order one. If $F(t)\propto t^n$ at short times, the time to the first success therefore scales as $N^{-1/n}$. For a fixed number of equally difficult ready questions, the mean number of agents per question remains proportional to $N$. With no extra waiting between attempts, the collective growth rate then scales as $N^{1/n}$. In the \emph{free-growth regime}, where agents continually pose new questions, we derive the critical posing probability above which the pool of open questions grows without bound.

We tested both coarse-graining steps with unmodified language-model agents in the fixed-pool regime (Section~\ref{sec:empirical}). The free-growth predictions remain untested. Simple phase-type distributions fit the durations and outcomes of single-agent attempts within sampling error in theorem proving \citep{nng4}, physical law discovery \citep{zheng2025newtonbench}, and equational reasoning \citep{bolan2025equational}. In the Equational Theories Project (ETP), we used single-agent measurements to predict completion times for groups of up to $256$ agents. The zeroth-order model predicted linear speedup throughout. With the same inputs, the model that tracked phase occupancies reproduced both the initial speedup and the slowdown in larger groups.

In summary, this work makes three main contributions. First, we develop a statistical-physics model of collective AutoResearch that separates the capabilities of individual agents from the rules for selecting questions and sharing results. Second, we use single-agent measurements and the structure of the knowledge hypergraph to predict how knowledge growth, completion time, and total agent effort scale with group size. Third, we establish when adding agents yields linear speedup and explain why the gains can diminish when agents compete for the same questions or must wait for earlier results.

\section{Background and related work}
\label{sec:related}
\textbf{AutoResearch.} AutoResearch systems run chemistry experiments, search for mathematical constructions, write papers, and generate hypotheses later tested experimentally \citep{boiko2023,romera2024,lu2026,gottweis2026,ghareeb2026}. Many agents now share verifiers, public leaderboards, and records of failed attempts \citep{bianchi2026einsteinarena,wang2026negative}. Studies of human research communities have linked the pace of discovery to the choice of experiments \citep{rzhetsky2015} and the size of the existing literature \citep{chu2021}.

\textbf{Scaling with the number of agents.} On fixed tasks, voting over more candidate answers can improve accuracy \citep{li2024more,chen2024more}, as can increasing the number of collaborating agents \citep{qian2025scaling}. Comparisons across group sizes must account for the computing budget \citep{fan2026collectiveai}. At a fixed budget, adding agents can lower performance \citep{kim2026scaling}. Scaling laws have also been proposed for automated scientific discovery \citep{zhang2025scalinglaws}. We ask how the rate of discovery scales with group size when each result can change the questions that other agents are working on.

\textbf{Collective behavior and coarse-graining.} A system of many interacting units exhibits collective behavior when the whole displays properties absent from any individual unit and not recoverable by simple summation \citep{anderson1972,castellano2009,tevrugt2023}. Studies of language-model agents have examined how individual behavior gives rise to collective opinions and conventions \citep{demarzo2026majority,tanaka2026lottery,el2026physics} and how group size and the pattern of interactions affect collective decisions \citep{flint2026groupsize,bertalanic2026ringelmann,lu2026topological}. Coarse-graining describes such a system using a few macroscopic variables, as in aggregate models of knowledge shared by humans and language models \citep{nettasinghe2026}. Such coarse-grained equations close only approximately, because unresolved microscopic details still influence the retained variables and must be approximated in terms of them \citep{givon2004}.

\section{A microscopic model of collective AutoResearch}
\label{sec:model}
We model $N$ agents coupled through a shared record, a growing knowledge hypergraph. By posing questions, agents add new nodes, and by researching those questions, they establish nodes through verified derivations. The record and the agents form a feedback loop: the current record constrains what each agent can do, while agent outputs drive its growth. Appendix~\ref{app:setting} details the modeling assumptions and their relation to formal accounts of scientific inquiry. Below, we define the knowledge hypergraph and admissible actions, and then describe individual behavior through phase-type distributions coupled through the shared record. This specifies the microscopic process from which Section~\ref{sec:identification} derives the coarse-grained dynamics.

\subsection{Knowledge hypergraph and agent actions}
\label{sec:frontier}\label{sec:locality}
The fixed hidden directed hypergraph $\mathcal H^\star=(V^\star,E^\star)$ represents possible statements and valid derivations using hyperedges with a single conclusion \citep{gallo1993}. A node $q$ is a statement, and a hyperedge $(P,q)$ means that the finite premise set $P\subseteq V^\star$ jointly suffices for $q\in V^\star$. This structure specifies validity independently of discovery. Agents cannot inspect it, and we do not require reconstructing it from their logs. Their shared record is the public knowledge hypergraph
\begin{equation}
 \mathcal H_t=(V_t,E_t,\ell_t),\qquad
 \ell_t:V_t\longrightarrow\{\mathrm{true},\mathrm{false},\mathrm{undetermined}\},
 \label{eq:sharedrecord}
\end{equation}
where $V_t\subseteq V^\star$ contains public statements and $E_t\subseteq E^\star$ contains their published derivations, each accepted by a \emph{verifier}. Labels give the status of each statement in the shared record. New statements are undetermined. True statements consist of the initial true seeds together with conclusions obtained by repeatedly applying recorded edges whose premises are all true (deductive closure), and false statements require verified refutations. Undetermined statements are \emph{open}, true ones \emph{established}, and true or false ones \emph{settled}.

Agent $i$ has direct access only to the shared record $\mathcal H_t$ and its private hypergraph $h_i(t)$ of unpublished outputs. Their union is the agent's \emph{view}, in which labels are computed from the combined contents. Its knowledge base $K_i(t)$ holds at most $C$ statements available for immediate use, including undetermined statements. We write $z_i(t)$ for its working state, which records the current action, the target question, the statements loaded for that target, and whatever internal state the agent's pipeline maintains. Together these variables define the system state
\begin{equation}
 \State_t=(\mathcal H_t,(h_i(t),K_i(t),z_i(t))_{i=1}^N). \label{eq:researchstate}
\end{equation}

An agent's two actions, \emph{posing a question} and \emph{researching a question}, are analogous to conjecturing and proving in the self-play system of \citet{dong2025stp}. In their theoretical analysis of self-play, \citet{chen2026selfplay} track how the prover's knowledge grows over successive training rounds. In our model, $t$ denotes elapsed time and individual actions have random durations.

In a posing action, the agent proposes a new statement for investigation without establishing it. Intermediate statements of a derivation to be recorded or shared also become nodes through posing. In a research action, or \emph{attempt}, the agent selects an open question $q$ as its target and seeks a verified derivation or refutation. Loading statements, reasoning, using tools, submitting a candidate, and giving up all occur within a research action. When an action ends, the agent chooses the next one, posing with probability $\alpha$ and researching otherwise ($\alpha$ is constant in the baseline of Section~\ref{sec:closedmodel}). Agent $i$ can derive $q$ only if some premise set of $q$ lies entirely in $K_i$:
\begin{equation}
 g_i(q,K_i)=\mathbf1\{\exists(P,q)\in E^\star:P\subseteq K_i\}=1.
 \label{eq:instancegate}
\end{equation}
This condition is hidden from the agent and does not guarantee that it finds a valid derivation. Section~\ref{sec:interaction} specifies how these actions update the hypergraphs and knowledge bases.

\subsection{Interacting dynamics}
\label{sec:interaction}\label{sec:rates}\label{sec:instance}\label{sec:minimaldescription}
An agent interacts with the record in two ways. It \emph{reads}: to start research it selects an open question in its view. During research it loads statements from its view into $K_i$, evicting a held statement when $K_i$ is full. It \emph{writes}: when an action ends, it adds its output to its private hypergraph $h_i$. Posing can produce a new undetermined statement. Research produces a \emph{result} (an accepted derivation $(P,q)$ with $P\subseteq K_i$, or an accepted refutation of $q$), a failure case listing the statements loaded for $q$, or nothing if the agent gives up. An accepted derivation also adds $q$ to $K_i$. Each new output is published with probability $\sigma$, or $\sigma_{\rm f}$ for a failure case, and enters $\mathcal H_t$ together with the private derivations it relies on. Labels are then recomputed in the shared record and in every view, and any ongoing research whose target has become true or false is canceled. A \emph{closure cascade} occurs when one result settles several questions. Under these rules, agents are coupled only through publication. Extensions such as cooperation among agents researching the same question introduce additional couplings.

Our first coarse-graining replaces each agent's pipeline with a statistical description. For each action type $r\in\{\mathrm{pose},\mathrm{res}\}$ of agent $i$, we model its duration $T$ (including verification time) and terminal outcome $J$ by a phase-type (PH) distribution:
\begin{equation}
 (T,J)\sim F^{\mathrm{PH}}_{i,r}(\,\cdot\mid I_i),
 \label{eq:actionlaw}
\end{equation}
where $I_i$ collects the inputs listed in assumption~A3 (Appendix~\ref{app:setting}). Here $T$ and $J$ are the absorption time and absorbing state of a finite continuous-time Markov chain. We call its transient states~\emph{phases}. The phase-type representation allows non-exponential durations while keeping the dynamics Markovian. It can approximate any joint distribution of a positive duration and finitely many outcomes \citep{bladt2017}.

For posing, $J$ is either a new question or no output. We treat posing as a black-box supply process specified by its rate, its yield $b$ (the probability of outputting a question), and the difficulty distribution of new questions, without modeling how questions are formulated. For research, $J$ is a result, a rejected submission, or giving up. Because questions can vary in difficulty relative to the domain, current record, and agent, each \emph{question class} carries its own phase-type parameters $(\beta,Q,s)$: initial phase distribution $\beta$, sub-generator $Q$, and success exit rates $s$ (Appendix~\ref{app:eventconventions}). In this representation, the working state $z_i$ records the action type, target question, and current phase $\phi_i$, capturing whatever internal progress affects transition rates, such as statements loaded at selected phase transitions.

For applications in which very early completions are rare, we also consider a \emph{shifted phase-type distribution}. An action begins with a fixed delay $d_c$ that depends on its question class $c$, followed by the phase-type process of Eq.~\eqref{eq:actionlaw}. Writing $T_{\rm PH}$ for the absorption time of the chain, the total duration is $T=d_c+T_{\rm PH}$. When $d_c>0$, we include the remaining delay in the agent's state to retain a Markovian description. We use this extension in the collective experiments of Section~\ref{sec:scalingtests}.

\textbf{An interpretation of the phases.} A phase need not correspond to a particular step in the agent's reasoning. Suppose, however, that a derivation of $q$ from the record consists of $n$ steps accepted one at a time by the verifier, with each accepted step retained. Let $\mu_k$ be the rate at which the agent submits candidates for step $k$ and $p_k$ the probability that a candidate is accepted. We model step $k$ as a phase with exit rate $\mu_kp_k$. We call $\chi_k=1/p_k$ the effective number of choices at step $k$. The geometric mean $\bar\chi=(\prod_{k=1}^n\chi_k)^{1/n}$ is the agent's per-step perplexity on this derivation \citep{jelinek1977}. The step count $n$ is set by the domain and the record, and the perplexity by the agent. Publishing an intermediate statement from this private derivation as an open question adds a node to the shared record (Appendix~\ref{app:finestructure}).

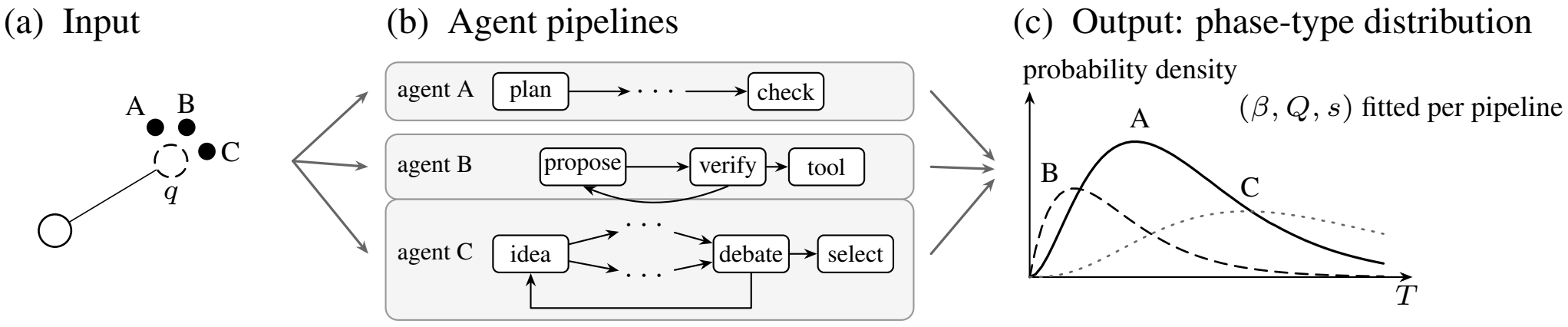
\begin{figure}[h]
\centering
\begin{tikzpicture}[>={Stealth[length=3.2pt,width=2.5pt]},line cap=round,line join=round,
  box/.style={draw=black,line width=.4pt,rounded corners=1.5pt,minimum width=6.5mm,minimum height=3.2mm,inner sep=1pt,font=\tiny,fill=white},
  que/.style={circle,draw=black,line width=.5pt,densely dashed,fill=white,inner sep=0pt,minimum size=2.8mm},
  est/.style={circle,draw=black,line width=.5pt,fill=white,inner sep=0pt,minimum size=2.8mm},
  ag/.style={circle,fill=black,inner sep=0pt,minimum size=1.5mm},
  dep/.style={line width=.3pt},
  ar/.style={line width=.4pt,->},
  big/.style={line width=.6pt,->,black!60},
  lab/.style={font=\scriptsize,inner sep=1pt},
  ttl/.style={font=\small,anchor=base west,inner sep=0pt}]

\node[ttl] at (0,2.15cm) {(a)\enspace Input};
\node[est] (v) at (.45cm,.45cm) {}; \node[que] (q) at (1.45cm,1.05cm) {};
\draw[dep] (v)--(q);
\node[lab,anchor=north] at (1.45cm,.87cm) {$q$};
\node[ag] (dA) at ($(q)+(115:.32cm)$) {}; \node[ag] (dB) at ($(q)+(65:.32cm)$) {}; \node[ag] (dC) at ($(q)+(15:.32cm)$) {};
\node[lab,anchor=south east] at ($(dA)+(-.04cm,.06cm)$) {A}; \node[lab,anchor=south] at ($(dB)+(0,.08cm)$) {B}; \node[lab,anchor=west] at ($(dC)+(.08cm,0)$) {C};
\draw[big] (2.5cm,1.05cm)--(3.15cm,1.65cm); \draw[big] (2.5cm,1.05cm)--(3.15cm,1.0cm); \draw[big] (2.5cm,1.05cm)--(3.15cm,.25cm);

\node[ttl] at (3.3cm,2.15cm) {(b)\enspace Agent pipelines};
\draw[fill=black!4,draw=black!40,line width=.4pt,rounded corners=3pt] (3.3cm,1.4cm) rectangle (7.85cm,1.9cm);
\draw[fill=black!4,draw=black!40,line width=.4pt,rounded corners=3pt] (3.3cm,.72cm) rectangle (7.85cm,1.28cm);
\draw[fill=black!4,draw=black!40,line width=.4pt,rounded corners=3pt] (3.3cm,-.32cm) rectangle (7.85cm,.72cm);
\begin{scope}[shift={(4.15cm,0)}]
\node[box] (p1) at (.4cm,1.65cm) {plan}; \node[lab] (p2) at (1.5cm,1.65cm) {$\cdots$}; \node[box] (p4) at (2.6cm,1.65cm) {check};
\draw[ar] (p1)--(p2); \draw[ar] (p2)--(p4);
\node[box] (l1) at (.85cm,1.0cm) {propose}; \node[box] (l2) at (2.1cm,1.0cm) {verify}; \node[box] (l3) at (2.95cm,1.0cm) {tool};
\draw[ar] (l1)--(l2); \draw[ar] (l2)--(l3); \draw[ar] (l2.south) to[bend left=22] (l1.south);
\node[box] (t0) at (.4cm,.25cm) {idea}; \node[lab] (t1) at (1.4cm,.5cm) {$\cdots$}; \node[lab] (t2) at (1.4cm,.06cm) {$\cdots$};
\node[box] (t3) at (2.3cm,.25cm) {debate}; \node[box] (t4) at (3.2cm,.25cm) {select};
\draw[ar] (t0)--(t1); \draw[ar] (t0)--(t2); \draw[ar] (t1)--(t3); \draw[ar] (t2)--(t3); \draw[ar] (t3)--(t4);
\draw[ar] (t3.south) -- ++(0,-.3cm) -| (t0.south);
\end{scope}
\node[lab,anchor=west,font=\tiny] at (3.36cm,1.65cm) {agent A}; \node[lab,anchor=west,font=\tiny] at (3.36cm,1.0cm) {agent B}; \node[lab,anchor=west,font=\tiny] at (3.36cm,.25cm) {agent C};
\draw[big] (8.0cm,1.65cm)--(8.55cm,1.05cm); \draw[big] (8.0cm,1.0cm)--(8.55cm,.98cm); \draw[big] (8.0cm,.25cm)--(8.55cm,.9cm);

\node[ttl] at (8.7cm,2.15cm) {(c)\enspace Output: phase-type distribution};
\begin{scope}[shift={(8.85cm,.05cm)}]
\draw[ar] (0,0)--(3.3cm,0); \node[lab,anchor=north] at (3.25cm,-.03cm) {$T$};
\draw[ar] (0,0)--(0,1.6cm); \node[lab,anchor=south west] at (-.1cm,1.62cm) {probability density};
\begin{scope}[x=1cm,y=.72cm]
\draw[line width=.6pt] plot[domain=0:3.05,samples=60] (\x,{14.5*\x*\x*exp(-2.2*\x)});
\draw[line width=.5pt,densely dashed] plot[domain=0:3.05,samples=60] (\x,{7.5*\x*exp(-2.6*\x)});
\draw[line width=.5pt,dotted,black!60] plot[domain=0:3.05,samples=60] (\x,{2.4*\x*\x*\x*exp(-1.6*\x)});
\end{scope}
\node[lab,anchor=south] at (.95cm,1.25cm) {A};
\node[lab,anchor=south east] at (.3cm,.78cm) {B};
\node[lab,anchor=south] at (1.9cm,.65cm) {C};
\node[lab,anchor=west] at (1.75cm,1.45cm) {$(\beta,Q,s)$ fitted per pipeline};
\end{scope}
\end{tikzpicture}
\caption{In the coarse-grained model, an action's duration and outcome follow a phase-type distribution regardless of the agent's pipeline. (a)~Three agents A, B, and C research the same open question $q$. (b)~Examples of their pipelines. (c)~For each pipeline, we fit a phase-type distribution $F^{\mathrm{PH}}$ with parameters $(\beta,Q,s)$. The curves show the probability density of the time $T$ at which the action returns its output.}
\label{fig:agentlaw}
\end{figure}

For the unshifted phase-type model, the phase transitions and action outcomes specify the event rates, while the read and write rules specify how each event updates the state. We combine the two through the generator, as in stochastic graph rewriting \citep{behr2016,behr2020}, summing each event's rate times the expected change it induces. Fix the hidden hypergraph, let $\mathcal E(S)$ be the set of events possible in state $S$ with rates $a_e(S)$, and let $S^{e}$ be the (possibly random) state immediately after event $e$. For every function $f$ of the state,
\begin{equation}
 (\mathcal Lf)(S)=\sum_{e\in\mathcal E(S)}a_e(S)\,
   \E\bigl[f(S^{e})-f(S)\bigr].
 \label{eq:labelledreferencegenerator}
\end{equation}
Each event belongs to one agent and is either a phase transition within an action (which may load a statement into $K_i$) or the end of an action (which executes the write rule and its consequences above). Both the completing agent and any agents whose attempts were canceled start new actions immediately. One run of this process is a \emph{campaign}. Full rules and phase-type details are given in Appendix~\ref{app:reference}. Since $\frac{\dd}{\dd t}\E[f(\State_t)]=\E[(\mathcal Lf)(\State_t)]$, Section~\ref{sec:identification} derives the coarse-grained dynamics from this generator.
\section{From agent behavior to collective dynamics}
\label{sec:identification}\label{sec:localupdates}
We now derive the coarse-grained dynamics of the record from the phase-type distributions of Section~\ref{sec:model}. Following the projection-operator strategy in statistical physics \citep{zwanzig1961,mori1965}, we compute the rates of change of the observables of interest from the generator and derive equations for any additional variables on which these rates depend. When this chain of equations does not terminate, we close it by time-scale separation or independence assumptions. Section~\ref{sec:exactbalances} derives the exact growth balance and two functionals of the phase-type distribution. Section~\ref{sec:closedmodel} then closes this balance at three levels of approximation. For the zeroth-order model, we work in the \emph{public setting}: all outputs are public, only true premises are used, and refutations, closure cascades, and pooling of knowledge bases across agents are excluded. By contrast, the phase-kept model (Eq.~\eqref{eq:phasekept}) and the estimate of the competition onset (Eq.~\eqref{eq:competitiononset}) directly handle both proofs and refutations as well as cancellations from closure cascades.
\subsection{\texorpdfstring{Collective variables}{Collective variables}}
\label{sec:exactbalances}\label{sec:actionlaw}
Let $M$ and $M_{\rm open}$ count the established and open statements of the record,
\begin{equation}
 M(t)=\#\{q\in V_t:\ell_t(q)=\mathrm{true}\},\qquad
  M_{\rm open}(t)=\#\{q\in V_t:\ell_t(q)=\mathrm{undetermined}\}.
 \label{eq:publicprogress}
\end{equation}
Let $M_{\rm ready}$ count the \emph{ready} questions, the open questions for which all premises of at least one valid derivation have been established. Only verified results increase $M$. Consider an agent researching $q$ in phase $\phi$ of its phase-type distribution $(\beta,Q,s)$ (Figure~\ref{fig:agentlaw}). Its action ends with a result at rate $s_{q\phi}$, the $\phi$-th component of $s$. Let $X_{q\phi}$ denote the number of agents in this state. Results then appear on $q$ at the exact rate $\lambda_q=\sum_\phi X_{q\phi}s_{q\phi}$, and the \emph{growth rate} is $\lambda=\sum_q\lambda_q$. When every result is published and establishes one statement, as in the public setting, the expected growth balance is therefore exact:
\begin{equation}
 \frac{\dd}{\dd t}\E[M]=\E[\lambda].
 \label{eq:growthbalance}
\end{equation}

This balance is not closed because the growth rate depends on the agents' phase occupancies. We call the start of a research action an \emph{entry}. Eliminating the phases makes the growth rate depend on past entry times (Appendix~\ref{app:phasememory}). When entry rates change slowly, only two functionals of the phase-type distribution remain. For fixed inputs $I_i$ and independent exponential cancellation at rate $\kappa$, the distribution gives the success probability per entry and the mean occupation time:
\begin{equation}
 L_{\rm s}(\kappa)=\E\bigl[e^{-\kappa T}\mathbf 1_{\{J=\mathrm{result}\}}\bigr]
   =\beta(\kappa\mathbf I-Q)^{-1}s,\qquad
 \tau_{\rm R}(\kappa)=\beta(\kappa\mathbf I-Q)^{-1}\mathbf 1.
 \label{eq:lawfunctionals}
\end{equation}%
Here $T$ and $J$ are the duration and outcome of Eq.~\eqref{eq:actionlaw}, and $\tau_{\rm R}$ is the mean time until completion or cancellation. The factor $e^{-\kappa T}$ is the probability that an action is not canceled before it ends at time $T$. At $\kappa>0$, $L_{\rm s}$ depends on the joint distribution of duration and outcome. Appendix~\ref{app:eventconventions} gives the corresponding expressions for actions with a fixed initial delay. Section~\ref{sec:closedmodel} combines these quantities with entry rates to construct the zeroth-order model.
\subsection{\texorpdfstring{The coarse-grained dynamics}{The coarse-grained dynamics}}
\label{sec:fieldequations}\label{sec:closure}\label{sec:contextlag}\label{sec:closedmodel}\label{sec:correspondence}
Our second coarse-graining constructs a three-level hierarchy of closures (Figure~\ref{fig:architecture}; Appendix~\ref{app:collectiveproofs}). We first derive a stationary \emph{zeroth-order model} on the record, then obtain a first-order linear response to weak additional mechanisms, and finally retain the phases of ongoing actions in the \emph{phase-kept model} to capture synchronized starts and closure cascades.

\textbf{Zeroth order: the baseline.} In the baseline, all agents are identical, choose open questions uniformly, and keep no memory between actions. Other agents cancel an ongoing action at a rate $\kappa_q$ that does not depend on its phase. Appendix~\ref{app:baselinedetails} lists all eight baseline assumptions.

Let $Z$ record each statement of $V^\star$ as unrevealed (not yet posed), open, or established. Its transition rates follow in four steps. (1)~An agent starts a new action as soon as the last one ends, posing with probability $\alpha$ and otherwise researching an open question. An action lasts on average $\bar\tau=\alpha\tau_{\rm pose}+(1-\alpha)M_{\rm open}^{-1}\sum_{q\ {\rm open}}\tau_q$, where $\tau_{\rm pose}$ is the mean duration of posing and $\tau_q$ is the mean duration of research on $q$. If $q$ is ready, $\tau_q=\tau_{\rm R}(\kappa_q)$ from Eq.~\eqref{eq:lawfunctionals}. If $q$ is not ready, no one can establish it, so $\tau_q=\tau_{\rm R}(0)$ under the phase-type distribution for questions that are not ready, which has no success exits ($s=0$). (2)~Each agent starts $(1-\alpha)/\bar\tau$ research actions per unit time, spread evenly over open questions, so $q$ receives entries at rate $\lambda^{\rm in}_q=N(1-\alpha)/(\bar\tau\,M_{\rm open})$. (3)~Each entry into $q$ succeeds with probability $L_{{\rm s},q}(\kappa_q)$ from Eq.~\eqref{eq:lawfunctionals}, averaged over the knowledge held at entry. This probability depends on the full duration--outcome distribution and cannot be determined from its mean alone. The research phase-type distribution therefore enters only through $\tau_{\rm R}$ in step~(1) and $L_{\rm s}$ in step~(3). (4)~When entry and cancellation rates vary slowly over the duration of an action, the phase occupancies have time to relax to their stationary values for a given record. This determines the mean fluxes of new results and questions. We then make a further approximation by taking these fluxes as the transition rates of a Markov jump process on $Z$. Given the current record, the waiting time to the next transition is then exponential. We use this zeroth-order model in the weak-competition regime, where cancellations during an action are rare ($\kappa_q\tau_q\ll1$). In the absence of closure cascades, this places $N$ well below the competition onset $N^*$ of Section~\ref{sec:scaling} (Appendix~\ref{app:baselinedetails}).

The jump process on $Z$ has two transitions: establishing an open ready question $q$ ($Z\to Z^{+q}$) and posing an unrevealed statement $u$ ($Z\to Z^{+u}$). Their rates are
\begin{equation}
\begin{gathered}
 W(Z\to Z^{+q})=\lambda^{\rm in}_qL_{{\rm s},q}
   =\frac{N(1-\alpha)}{\bar\tau(Z)\,M_{\rm open}(Z)}\,L_{{\rm s},q}(\kappa_q;Z),\\
 W(Z\to Z^{+u})=\frac{N\alpha}{\bar\tau(Z)}\,p^{\rm pose}_u(Z),
\end{gathered}
 \label{eq:jumprates}
\end{equation}
where $p^{\rm pose}_u$ is the probability that a posing action outputs $u$ given the current record. We use $V^\star$ to index possible proposals, even though agents cannot inspect $\mathcal H^\star$. All other rates are zero. The cancellation rate $\kappa_q\simeq(N-1)W(Z\to Z^{+q})/N$ equals the combined success rate of the other agents researching $q$ (excluding closure cascades), and is solved together with $W$. The probability $P_t(Z)$ that the record is in state $Z$ at time $t$ obeys the master equation
\begin{equation}
 \frac{\dd}{\dd t}P_t(Z)=\sum_{Z'}\bigl[W(Z'\to Z)\,P_t(Z')-W(Z\to Z')\,P_t(Z)\bigr],
 \label{eq:masterequation}
\end{equation}
where the first term represents probability flowing into $Z$ and the second probability flowing out. The state $Z$ tracks the record alone: agents enter only through $N$, $\alpha$, the mean posing duration $\tau_{\rm pose}$, the posing kernel $p^{\rm pose}_u$, and the phase-type functionals $L_{\rm s}$ and $\tau_{\rm R}$.

\textbf{First order: weak mechanisms.} The baseline omits mechanisms such as target policies, memory, and failure lists. A weak mechanism that introduces no new slow variable (no variable persisting beyond a single action) changes only three quantities of a question: the probability $\pi_q$ that an entering agent chooses it, the success probability per entry $\ell_q=L_{{\rm s},q}(\kappa_q)$, and the mean time $\tau_q$ spent on it. By the renewal reward theorem, the growth rate is
\begin{equation}
 \lambda=\frac{N(1-\alpha)}{\bar\tau}\sum_q\pi_q\ell_q,\qquad
 \bar\tau=\alpha\tau_{\rm pose}+(1-\alpha)\sum_q\pi_q\tau_q,
 \label{eq:rateinputs}
\end{equation}
which reduces to $\sum_qW(Z\to Z^{+q})$ when $\pi_q=1/M_{\rm open}$. At fixed $N$ and $\alpha$, small changes in these quantities produce the relative response
\begin{equation}
 \frac{\delta\lambda}{\lambda}
  =\frac{\delta\bigl(\sum_q\pi_q\ell_q\bigr)}{\sum_q\pi_q\ell_q}
  -\frac{\delta\bar\tau}{\bar\tau}.
 \label{eq:relativeresponse}
\end{equation}%
The first term captures the change in results per action, while the second captures the time cost: a mechanism that raises $\ell_q$ but lengthens actions, such as consulting failure lists, can lower $\lambda$. We expand to first order in the changes to $\pi_q$, $\ell_q$, and $\tau_q$, keeping the full dependence of $L_{\rm s}(\kappa)$ and $\tau_{\rm R}(\kappa)$ on $\kappa$. Table~\ref{tab:assumptions} and Appendix~\ref{app:corrections} summarize the effect of relaxing each assumption. Relaxing the public setting introduces a slow variable and therefore extends the state; for example, private failure cases require tracking who knows which failure. Note also that Eq.~\eqref{eq:jumprates} allows each question to carry its own fixed difficulty, while fitting a single phase-type distribution per question class treats all attempts in that class as identically distributed; the two agree at one attempt per question and diverge when questions are attempted repeatedly (Appendix~\ref{app:quenched}). Finally, both stationary closures (zeroth and first order) assume that the phase occupancies have relaxed. They fail whenever many actions start together, such as at $t=0$, during a race on a single new question (Appendix~\ref{app:raceproof}), or after a closure cascade. In those situations, the phases must be retained.

\textbf{Keeping the phases.} To describe these transients, we retain the vector $x_c(t)$ of mean phase occupancies for each question class $c$ with phase parameters $(\beta_c,Q_c,s_c)$. For $\alpha=0$ with all open questions ready, the dynamics between results obeys
\begin{equation}
 \dot x_c=x_c\,Q_c+a_c(t)\,\beta_c,\qquad
  \lambda(t)=\sum_c x_c(t)\,s_c,
 \label{eq:phasekept}
\end{equation}
where $a_c(t)$ is the rate at which agents finish the initial delay and begin the phases of class $c$. All $N$ agents start at $t=0$. Whenever an attempt ends, the agent immediately chooses an open question uniformly at random. For a question of class $c$, the agent waits for a time $d_c\geq0$ before beginning the phases, unless the question is settled in the meantime.

Results occur at rate $\lambda(t)$. Each result changes the shared record and may settle several questions at once. Agents still working on these questions, including those in their initial delay, are reassigned to the remaining open questions. These changes in the record redistribute the phase occupancies, which in turn determine the rate of subsequent results. Computing this rate from mean occupancies is a mean-field approximation. Appendix~\ref{app:phasememory} gives the complete dynamics and tests the approximation against simulations of individual agents.

At fixed entry rates, with cancellation approximated by independent exponential clocks throughout each action, the stationary phase occupancies recover the research rates of Eq.~\eqref{eq:jumprates}. The time-dependent equations also describe the initial buildup of activity and its redistribution after each result. In particular, when all $d_c>0$, $\lambda(t)$ remains zero until the first delay ends, whereas the stationary model allows results from the outset.

\textbf{Physical interpretation.} Write $U_q$, $O_q$, and $H_q$ for a statement that is unrevealed, open, and established, respectively. Posing corresponds to $U_q\to O_q$, and establishing $q$ through premise set $P$ corresponds to
\begin{equation}
 O_q+\sum_{v\in P}H_v\;\longrightarrow\;H_q+\sum_{v\in P}H_v.
 \label{eq:catalyticscheme}
\end{equation}%
Because an established result can act as a catalyst for later results and no result is ever removed, the coarse-grained dynamics is a purely growing catalytic reaction network \citep{hordijk2004}, with multiple premise sets of the same statement acting as alternatives. Further physical discussion, including the reachability bound on what can be established and a comparison with other growth models, is given in Appendices~\ref{app:structuralproofs} and~\ref{app:comparisonmodels}.

\section{\texorpdfstring{Scaling laws}{Scaling laws}}
\label{sec:scaling}\label{sec:phasediagram}\label{sec:regimes}\label{sec:opportunity}\label{sec:learning}\label{sec:growthlaws}\label{sec:transition}
The dynamics of Section~\ref{sec:identification} exhibits two distinct regimes. In the fixed-pool regime ($\alpha=0$), progress is measured by the completion time $T_L^{(N)}$, the time at which $L$ of the initially open questions are settled, and by the total agent time $N\E[T_L^{(N)}]$ \citep[cf.][]{fan2026collectiveai}. In the free-growth regime ($\alpha>0$), the number of open questions $M_{\rm open}(t)$ can stabilize or grow without bound, depending on the balance between posing and research. Adding agents can shorten the completion time while increasing total agent time.

\textbf{Linear speedup ($1/N$ collapse).} Doubling the number of agents can halve the completion time while leaving the total agent time unchanged. In the zeroth-order model of Eq.~\eqref{eq:masterequation}, suppose that cancellation is absent and individual behavior is independent of group size. At any given record, every transition rate is then proportional to $N$. Starting from the same initial record, we obtain
\begin{equation}
 M_N(t)\overset d=M_1(Nt),\qquad
 T_L^{(N)}\overset d=T_L^{(1)}/N.
 \label{eq:linearspeedup}
\end{equation}
This distributional identity is exact for the zeroth-order model. In the microscopic dynamics, successive results can remain correlated in time even when the phase occupancies are stationary. Fluctuations can therefore depart from Eq.~\eqref{eq:linearspeedup} even when the mean growth curves coincide as functions of $Nt$ (Appendix~\ref{app:scalingproof}). Synchronized starts and restarts after a closure cascade can also break the collapse of the mean curves.

\textbf{Search dilution.} As the record grows, blind (uniformly random) search makes needed premises harder to find. Let $x(t)$ approximate the number of established statements. If the growth rate per agent $\lambda/N$ falls as $x^{-d}$, with fixed $d\geq0$, then
\begin{equation}
 x(t)\propto(Nt)^{1/(d+1)}
 \label{eq:knowledgegrowth}
\end{equation}
once new results far outnumber the seeds, provided competition is weak and the share of open questions that are ready stays constant. Under blind search, $d$ counts the premises still to be loaded (Appendix~\ref{app:searchproof}). If directed search keeps the probability of loading a needed premise bounded away from zero as the record grows, this slowdown disappears ($d=0$ yields linear growth).

\textbf{Competition onset.} Competition matters when another agent can settle the same question during a typical attempt. The phase-type distribution fitted to single-agent data gives the success probability $q_{\rm s}$ of an uncanceled attempt, while $M_{\rm ready}$ counts the ready questions. Because $M_{\rm ready}$ depends on the hidden hypergraph and the current record, it must be estimated separately from the phase-type distribution whenever the hidden hypergraph is unknown. If all agents research equally difficult ready questions and choose among them uniformly, the \emph{competition onset} $N^*$ is estimated by
\[
 q_{\rm s}=\beta(-Q)^{-1}s,\qquad
 N^*\approx\frac{M_{\rm ready}}{q_{\rm s}}.
\]
The mean attempt duration drops out because competitors' success rates scale inversely with it. This estimate assumes one settled question per result. When a result also settles other questions in a closure cascade, as in the ETP instance of Section~\ref{sec:scalingtests}, we measure the settlement rate from single-agent campaigns instead. If a single-agent campaign settles $L$ of its $M_{\rm open}(0)$ open questions in time $T_L^{(1)}$, the effective settlement rate per open question is
\[
 r_L=\frac{1}{T_L^{(1)}}\ln\frac{M_{\rm open}(0)}{M_{\rm open}(0)-L}.
\]
Under the $1/N$ scaling of Eq.~\eqref{eq:linearspeedup}, we estimate that the other $N-1$ agents settle a given agent's target at rate $(N-1)r_L$. Equating the corresponding time $1/[(N-1)r_L]$ to the mean uncanceled attempt duration $\E[T]$ gives
\begin{equation}
 N^*_L=1+\frac{1}{r_L\,\E[T]}.
 \label{eq:competitiononset}
\end{equation}
When each result settles a single question, $r_L\approx q_{\rm s}/(\E[T]M_{\rm ready})$ and $N^*_L$ recovers the estimate above. Canceling unfinished work can discard useful progress, yet it can also free agents from long attempts unlikely to succeed. The net effect depends on the relative durations of successful and unsuccessful attempts.

\textbf{Crowding.} When many agents race on the same questions ($N\gg M_{\rm ready}$), the gain depends on the chance of a very fast success. Suppose the probability of success by a short time $t$ grows as $t^n$, as occurs when a result requires $n$ verified steps in sequence (Section~\ref{sec:interaction}). The phase occupancies reflect agents' ongoing progress and when they began working on each question. In a fixed pool of equally difficult ready questions with all agents researching and no extra waiting between attempts, the phase-kept model gives
\[
 \lambda\propto N^{1/n},\qquad N/\lambda\propto N^{(n-1)/n}.
\]
For a fixed number $L$ of results, $\E[T_L^{(N)}]\propto N^{-1/n}$. Retaining the phases alters the numerical prefactor through the timing of entries, while leaving the exponents unchanged. For $n=2$, four times as many agents produce only twice as many results per unit time, doubling the agent time per result. Varying question difficulty, introducing dependencies among questions, or enforcing a minimum action duration can alter this scaling.

\textbf{Sequential floor.} If settling the $L$ questions requires at least $D_L$ actions in sequence, each starting after the previous result and taking at least $t_{\min}>0$, then $T_L^{(N)}\geq D_Lt_{\min}$. Extra agents cannot remove this \emph{sequential floor}, and the mean action duration alone does not determine it.

\textbf{Free growth and posing.} Increasing $\alpha$ trades current research for future questions, while increasing $\sigma$ publishes more outputs and avoids duplicated private work. In the free-growth regime ($\alpha>0$) with posing yield $b$ and heterogeneous question difficulty, harder questions stay open longer, in inverse proportion to their success probability when cancellation is negligible. As a result, the pool of open questions remains bounded only up to the threshold $\alpha_c=H_{\rm s}/(b+H_{\rm s})$, where $H_{\rm s}$ is the harmonic mean of single-agent success probabilities across newly posed questions. At a fixed mean success probability, variation across questions lowers this threshold (Appendix~\ref{app:supplyproof}). Below $\alpha_c$, cancellation holds the pool at $M_{\rm open}^*\propto N$. Above $\alpha_c$, or whenever unsolvable questions enter so that $H_{\rm s}=0$, the pool grows linearly in time and fills with harder questions (Appendix~\ref{app:poolbalance}).

\textbf{Scope of empirical tests.} Section~\ref{sec:scalingtests} examines how closely completion times for unmodified agents follow $1/N$ scaling in the fixed-pool regime ($\alpha=0$). It also compares the predicted competition scales $N_L^*$ with the group sizes at which the speedup begins to diminish. Appendix~\ref{app:corridor} tests the crowding exponent $1/n$ and the sequential floor $D_Lt_{\min}$ in synthetic worlds. The growth law of Eq.~\eqref{eq:knowledgegrowth} and the free-growth laws ($\alpha>0$) remain untested theoretical predictions.
\section{\texorpdfstring{Experiments}{Experiments}}
\label{sec:empirical}\label{sec:validation}
The experiments test whether the two coarse-graining steps lose necessary information. Section~\ref{sec:actionlawtests} tests the phase-type distribution of an action (Section~\ref{sec:interaction}) on unmodified agents. Section~\ref{sec:scalingtests} compares the coarse-grained dynamics computed from it with campaigns of many agents.
\subsection{\texorpdfstring{First coarse-graining: the phase-type distribution of an action}{First coarse-graining: the phase-type distribution of an action}}
\label{sec:actionlawtests}
For each attempt by a single agent, we recorded how long it lasted and whether the answer passed verification. We used unmodified agents to prove lemmas in the Natural Number Game in Lean \citep{nng4}, recover hidden physical laws in NewtonBench \citep{zheng2025newtonbench}, and prove or refute implications between equational laws in the Equational Theories Project (ETP) \citep{bolan2025equational}. We ran Claude Code and the NewtonBench agent with Haiku~4.5 or Sonnet~5, and Codex with gpt-5.5.

The Lean experiments illustrate why both measurements matter. On the same lemmas, all three language models took longer on average when we withheld the premises needed for the proof. Yet Sonnet~5 and gpt-5.5 still proved almost every lemma. In a group, that extra time gives another agent a chance to settle the question first.

\begin{figure}[ht]
\centering
\includegraphics[width=\linewidth]{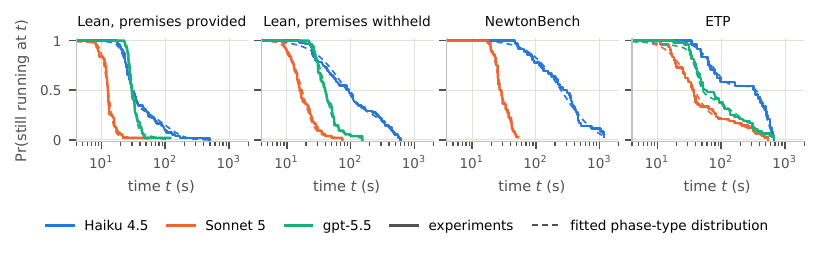}
\caption{Fraction of single-agent attempts still in progress after $t$ seconds. Solid curves show measurements and dashed curves show two-branch hyper-Erlang fits. Each fit lies within the $95\%$ sampling band of the corresponding measurements.}
\label{fig:actionlawtasks}
\end{figure}

We fitted duration and outcome jointly using a hyper-Erlang distribution. An attempt follows one of two branches, each a sequence of exponential phases with its own probability of success at the end. We estimated the five continuous parameters using the EM algorithm \citep{asmussen1996,thummler2006}, with Jeffreys smoothing for the success probability of each branch. We chose the number of phases per branch by five-fold cross-validation. In all three domains, the fits reproduce both the fraction of attempts still in progress at time $t$ (Figure~\ref{fig:actionlawtasks}) and the fraction that have succeeded by then (Figure~\ref{fig:actionlawtasksresults}) within sampling error. A single exponential phase gave a lower held-out likelihood in every case (Appendix~\ref{app:actionlawexperiments}).

\subsection{\texorpdfstring{Second coarse-graining: scaling laws}{Second coarse-graining: scaling laws}}
\label{sec:scalingtests}
\begingroup
We tested the fixed-pool scaling laws of Section~\ref{sec:scaling} with groups of $1$ to $256$ Claude Code agents running Sonnet~5. Each group started with the same $439$ open questions from ETP \citep{bolan2025equational}. For each attempt the scheduler assigned the agent a question drawn uniformly from those still open. The agent tried to prove the implication or refute it with a finite counterexample. All agents shared one record. A proof could settle further questions by transitivity, and one counterexample could refute many implications at once.

For this test we fitted the single-agent distributions anew, using four campaigns with $N=1$ on the same set of questions. We treated true and false implications as separate classes so that both the zeroth-order and phase-kept models include refutations. For each class, we fitted a shifted phase-type distribution consisting of a fixed delay followed by a chain of exponential phases (Appendix~\ref{app:etplarge}). Both models used the same fitted distributions, the same implication hypergraph and the same fixed pool of candidate counterexample tables to compute deductive closure (Appendix~\ref{app:baselinedetails}). We fitted no parameters to multi-agent campaigns. We computed the phase-kept model's predictions for the original campaigns after those campaigns had ended.\footnote{For the original campaigns we registered predictions from a separate simulator that resamples single-agent attempts. Its predictions agree closely with those of the phase-kept model. At $N=4$ and $8$ combined, it passed five of eight checks, one short of the required six. It also underestimated the time to settle nine tenths of the questions at $N=256$ (Appendices~\ref{app:scalingexperiments}, \ref{app:etplarge} and~\ref{app:baselines}).}

\begin{figure}[ht]
\centering
\includegraphics[width=\linewidth]{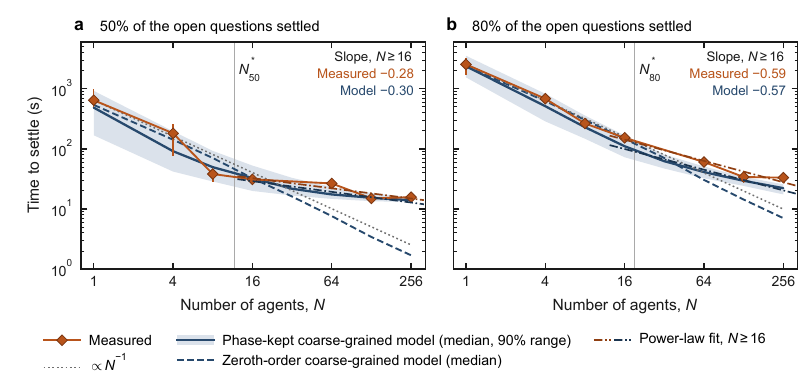}
\caption{Time to settle (a)~half and (b)~four fifths of the initially open ETP questions. Points show the mean and range of four campaigns at each $N\leq8$ and one campaign at each larger $N$. For $N\geq16$, we used $16$ concurrent processes and replayed events in virtual time. This preserves the order of events in a simultaneous run if server load does not affect attempt durations or outcomes. Load varied across campaigns (Appendix~\ref{app:etplarge}). Vertical lines mark the competition onset $N_L^*$ estimated from single-agent campaigns. Dash-dotted lines show power-law fits for $N\geq16$.}
\label{fig:etpscaling}
\end{figure}

Figure~\ref{fig:etpscaling} shows the completion times $T_{50}$ and $T_{80}$, the times to settle half and four fifths of the $439$ initially open questions. The subscript gives $L$ as a percentage of these questions. Over the range $1\leq N\leq16$, the overall trend in both completion times was close to the $1/N$ scaling predicted by Eq.~\eqref{eq:linearspeedup}. In larger groups $T_{50}$ nearly leveled off. $T_{80}$ continued to fall, though more slowly than $1/N$. The phase-kept model reproduces the slopes of both curves on either side of the bend. With the same inputs, the zeroth-order model predicts nearly linear speedup throughout.

The difference lies in how actions begin. The zeroth-order model uses stationary rates from the outset. Even when all agents have just started, it treats some as if they were already close to finishing. In the phase-kept model the rate at which results appear starts at zero and builds up as agents pass through the initial delay and the early phases of their attempts (Section~\ref{sec:closedmodel}).

Adding agents shortens the time the group needs to reach a target without shortening the time scale of an individual attempt. A large group can therefore reach the target while the distribution of agents across phases is still relaxing. In each of the two largest groups, the first ten results settled half the questions through deductive closure. All ten came from attempts that began at $t=0$. Doubling the group from $128$ to $256$ gave twice as many chances of an early success, yet the tenth result arrived at almost the same time. The fitted delay approximates how rare very early successes are. Some refutations took even less time (Appendix~\ref{app:etplarge}), so this delay cannot serve as the strict lower bound $t_{\min}$ of Section~\ref{sec:scaling}.

Agents can compete even when they work on different questions. In the campaign with $128$ agents, the first counterexample alone settled $104$ questions. Agents still working on any of them had to start over on other questions. The competition scales $N_L^*$ estimated from single-agent campaigns using Eq.~\eqref{eq:competitiononset} are of the same order as the group sizes at which the speedup begins to diminish. The observed cancellations suggest that competition becomes appreciable in this range, although the data are too sparse to verify the predicted onset quantitatively. The phase-kept model captures the rise in the fraction of canceled attempts but overestimates it at $N=16$ (Table~\ref{tab:etponset}). Turning off cancellation in the model barely changes the slopes (Appendix~\ref{app:baselines}).

The agreement weakens late in a campaign. For every group of $16$ or more agents, the phase-kept model underestimated $T_{90}$, the time to settle nine tenths of the initially open questions (Table~\ref{tab:finiteworld}). As agents settle the easier questions, those still open tend to be harder than the average for their class (Appendices~\ref{app:etplarge} and~\ref{app:quenched}).
\endgroup
\section{Discussion}
\label{sec:discussion}\label{sec:conclusion}
An agent may spend a long time on a proof because it chose a poor approach or because the statement is hard to prove. A second agent can try a different approach, but it faces the same statement. For a given agent and a fixed shared record, differences in difficulty that persist across attempts are a form of \emph{quenched disorder}.

Fitting one phase-type distribution per question class amounts to an \emph{annealed approximation}. Each attempt effectively draws a fresh difficulty, even on a question the agent has tried before. Tracking the phase occupancies tells us how far the agents have progressed. It cannot recover the differences between questions that we averaged out in the fit.

Let $S_q(t)$ be the probability that a single uninterrupted attempt on question $q$ has produced no result by time $t$. For one attempt on a randomly chosen question, both descriptions give the same average over the class. Now let two identical agents start on the same question, with independent attempts given $q$ and the record. In the quenched case we multiply the probabilities before averaging over questions. In the annealed case we average first. By Eq.~\eqref{eq:quenchedjensen}, the two predictions for the probability that neither agent succeeds by $t$ differ by the variance across questions,
\[
 \underbrace{\E_q[S_q(t)^2]}_{\text{quenched}}
 -
 \underbrace{\bigl(\E_q[S_q(t)]\bigr)^2}_{\text{annealed}}
 = \operatorname{Var}_q[S_q(t)].
\]
Whenever this variance is positive, the annealed approximation overestimates the gain in success probability from adding a second agent to the same question.

In a fixed pool, easy questions tend to be settled first. As the pool shrinks, more agents work on each remaining question, and those questions tend to be harder. This selection helps explain why even the phase-kept model underestimates $T_{90}$ on ETP (Appendix~\ref{app:quenched}). It suggests a further collective variable, the distribution of difficulty among the open questions (Appendix~\ref{app:poolbalance}).

Our next goal is to measure the difficulty of individual nodes in the knowledge hypergraph. The success curve $1-S_q(t)$ describes how hard question $q$ is for a given agent and state of the record. A new premise can make several questions easier at once, so these curves can change as the record grows. Running large campaigns to completion would let us test whether tracking these changes improves predictions for the time needed to settle the final tenth of the questions.
\label{maintextend}
\subsubsection*{Acknowledgments}
The author is grateful to Xiaotong Ji for valuable and stimulating discussions.

\section*{AI use statement}
We used generative AI to assist with writing and proofreading the manuscript. The experiments in Section~\ref{sec:empirical} studied language-model agents working individually and in groups.
\setlength{\bibsep}{3pt plus 0.5pt minus 0.8pt}
\bibliography{refs}
\bibliographystyle{iclr2027_conference}
\clearpage
\appendix
\setcounter{figure}{0}
\renewcommand{\thefigure}{A\arabic{figure}}
\renewcommand{\theHfigure}{appendix.\arabic{figure}}
\section*{Organization of the appendices}
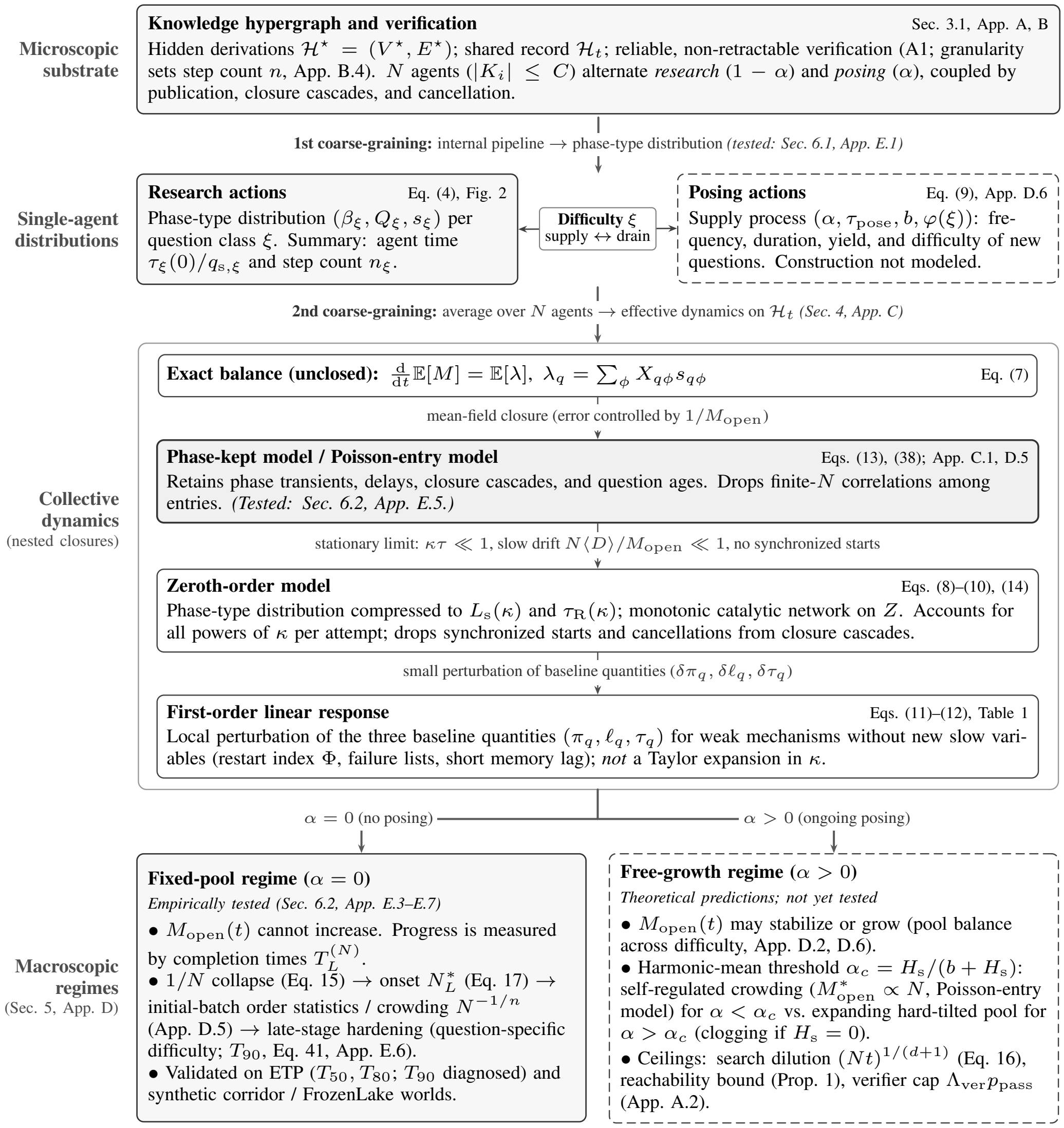
\begin{figure}[!htbp]
\centering
\begin{tikzpicture}[
  >={Stealth[length=3.2pt,width=2.5pt]},
  line cap=round, line join=round,
  tier/.style={font=\scriptsize\bfseries,text=black!70,align=right,text width=1.55cm,inner sep=0pt},
  boxsolid/.style={draw=black!80,line width=.5pt,rounded corners=2.5pt,fill=black!3,inner sep=4pt,align=left,font=\scriptsize},
  boxwhite/.style={draw=black!75,line width=.45pt,rounded corners=2.5pt,fill=white,inner sep=4pt,align=left,font=\scriptsize},
  boxdash/.style={draw=black!75,line width=.45pt,densely dashed,rounded corners=2.5pt,fill=white,inner sep=4pt,align=left,font=\scriptsize},
  bigar/.style={line width=.75pt,->,black!65},
  smar/.style={line width=.45pt,->,black!70},
  pill/.style={font=\tiny,text=black!80,fill=white,align=center,inner sep=1.5pt}
]

\node[boxsolid, text width=11.6cm, anchor=north west] (T1) at (1.85cm, 0cm) {%
  \textbf{Knowledge hypergraph and verification} \hfill {\tiny Sec.~\ref{sec:frontier},\ App.~\ref{app:setting},\ \ref{app:reference}}\\[1.5pt]
  Hidden derivations $\mathcal H^\star=(V^\star,E^\star)$; shared record $\mathcal H_t$; reliable, non-retractable verification (A1; granularity sets step count $n$, App.~\ref{app:finestructure}). $N$ agents ($|K_i|\le C$) alternate \emph{research} ($1-\alpha$) and \emph{posing} ($\alpha$), coupled by publication, closure cascades, and cancellation.%
};
\node[tier, anchor=east] at ($(T1.west)+(-.22cm,0)$) {Microscopic\\substrate};

\coordinate (T1bot) at ($(T1.south)+(0,-.04cm)$);
\coordinate (T2top) at ($(T1.south)+(0,-.76cm)$);
\draw[bigar] (T1bot) -- (T2top);
\node[pill] at ($(T1bot)!.48!(T2top)$)
  {\textbf{1st coarse-graining:} internal pipeline $\to$ phase-type distribution \textit{(tested: Sec.~\ref{sec:actionlawtests}, App.~\ref{app:actionlawexperiments})}};

\node[boxsolid, text width=4.62cm, minimum height=1.38cm, anchor=north west] (T2L) at (1.85cm, 0cm |- T2top) {%
  \textbf{Research actions} \hfill {\tiny Eq.~\eqref{eq:actionlaw},\ Fig.~\ref{fig:agentlaw}}\\[1.5pt]
  Phase-type distribution $(\beta_\xi,Q_\xi,s_\xi)$ per question class $\xi$. Summary: agent time $\tau_\xi(0)/q_{{\rm s},\xi}$ and step count $n_\xi$.%
};
\node[boxdash, text width=4.62cm, minimum height=1.38cm, anchor=north east] (T2R) at (13.73cm, 0cm |- T2top) {%
  \textbf{Posing actions} \hfill {\tiny Eq.~\eqref{eq:jumprates},\ App.~\ref{app:poolbalance}}\\[1.5pt]
  Supply process $(\alpha,\tau_{\rm pose},b,\varphi(\xi))$: frequency, duration, yield, and difficulty of new questions. Construction not modeled.%
};
\draw[<->, line width=.5pt, black!75] (T2L.east) -- (T2R.west);
\node[font=\tiny\bfseries, fill=white, draw=black!50, rounded corners=1.5pt, inner sep=2pt, align=center]
  at ($(T2L.east)!.5!(T2R.west)$) {Difficulty $\xi$\\[-1pt]{\normalfont\tiny supply $\leftrightarrow$ drain}};
\node[tier, anchor=east] at ($(T2L.west)+(-.22cm,0)$) {Single-agent\\distributions};

\coordinate (T2mid) at ($(T2L.south east)!.5!(T2R.south west)$);
\coordinate (T3top) at ($(T2mid)+(0,-.76cm)$);
\draw[bigar] ($(T2mid)+(0,-.04cm)$) -- (T3top);
\node[pill] at ($(T2mid)!.48!(T3top)$)
  {\textbf{2nd coarse-graining:} average over $N$ agents $\to$ effective dynamics on $\mathcal H_t$ \textit{(Sec.~\ref{sec:identification}, App.~\ref{app:collectiveproofs})}};

\node[boxwhite, text width=11.1cm, anchor=north, inner sep=3pt] (T3ex) at ($(T3top)+(0,-.14cm)$) {%
  \textbf{Exact balance (unclosed):}\enspace $\frac{\dd}{\dd t}\E[M]=\E[\lambda]$,\enspace $\lambda_q=\sum_\phi X_{q\phi}s_{q\phi}$ \hfill {\tiny Eq.~\eqref{eq:growthbalance}}%
};

\node[boxsolid, line width=.65pt, fill=black!6, text width=11.1cm, anchor=north, inner sep=3.5pt] (T3pk) at ($(T3ex.south)+(0,-.54cm)$) {%
  \textbf{Phase-kept model / Poisson-entry model} \hfill {\tiny Eqs.~\eqref{eq:phasekept},\ \eqref{eq:phasearrivalscaling};\ App.~\ref{app:phasememory},\ \ref{app:crowdingproof}}\\[1pt]
  Retains phase transients, delays, closure cascades, and question ages. Drops finite-$N$ correlations among entries. \textit{(Tested: Sec.~\ref{sec:scalingtests}, App.~\ref{app:corridor}.)}%
};

\node[boxwhite, text width=11.1cm, anchor=north, inner sep=3.5pt] (T3z) at ($(T3pk.south)+(0,-.58cm)$) {%
  \textbf{Zeroth-order model} \hfill {\tiny Eqs.~\eqref{eq:lawfunctionals}--\eqref{eq:masterequation},\ \eqref{eq:catalyticscheme}}\\[1pt]
  Phase-type distribution compressed to $L_{\rm s}(\kappa)$ and $\tau_{\rm R}(\kappa)$; monotonic catalytic network on $Z$. Accounts for all powers of $\kappa$ per attempt; drops synchronized starts and cancellations from closure cascades.%
};

\node[boxwhite, text width=11.1cm, anchor=north, inner sep=3.5pt] (T3f) at ($(T3z.south)+(0,-.54cm)$) {%
  \textbf{First-order linear response} \hfill {\tiny Eqs.~\eqref{eq:rateinputs}--\eqref{eq:relativeresponse},\ Table~\ref{tab:assumptions}}\\[1pt]
  Local perturbation of the three baseline quantities $(\pi_q,\ell_q,\tau_q)$ for weak mechanisms without new slow variables (restart index $\Phi$, failure lists, short memory lag); \emph{not} a Taylor expansion in $\kappa$.%
};

\draw[draw=black!40, line width=.45pt, rounded corners=3pt]
  ($(T3ex.north west)+(-.25cm,.14cm)$) rectangle ($(T3f.south east)+(.25cm,-.14cm)$);
\node[tier, anchor=east] at ($(T3pk.west)+(-.47cm,-.50cm)$) {Collective\\dynamics\\[-1pt]{\normalfont\tiny (nested closures)}};

\draw[smar] (T3ex.south) -- (T3pk.north);
\node[pill] at ($(T3ex.south)!.48!(T3pk.north)$)
  {mean-field closure (error controlled by $1/M_{\rm open}$)};

\draw[smar] (T3pk.south) -- (T3z.north);
\node[pill] at ($(T3pk.south)!.48!(T3z.north)$)
  {stationary limit: $\kappa\tau\ll 1$, slow drift $N\langle D\rangle/M_{\rm open}\ll 1$, no synchronized starts};

\draw[smar] (T3z.south) -- (T3f.north);
\node[pill] at ($(T3z.south)!.48!(T3f.north)$)
  {small perturbation of baseline quantities ($\delta\pi_q,\delta\ell_q,\delta\tau_q$)};

\coordinate (T3bot) at ($(T3f.south)+(0,-.14cm)$);
\coordinate (Split) at ($(T3bot)+(0,-.38cm)$);
\coordinate (T4top) at ($(Split)+(0,-.44cm)$);

\node[boxsolid, text width=5.50cm, minimum height=3.45cm, anchor=north west] (T4L) at (1.85cm, 0cm |- T4top) {%
  \textbf{Fixed-pool regime ($\alpha=0$)}\\[1pt]
  \textit{\tiny Empirically tested (Sec.~\ref{sec:scalingtests},\ App.~\ref{app:etplarge}--\ref{app:baselines})}\\[2pt]
  \raggedright
  $\bullet$ $M_{\rm open}(t)$ cannot increase. Progress is measured by completion times $T_L^{(N)}$.\\
  $\bullet$ $1/N$ collapse (Eq.~\ref{eq:linearspeedup}) $\to$ onset $N^*_L$ (Eq.~\ref{eq:competitiononset}) $\to$ initial-batch order statistics / crowding $N^{-1/n}$ (App.~\ref{app:crowdingproof}) $\to$ late-stage hardening (question-specific difficulty; $T_{90}$, Eq.~\ref{eq:quenchedjensen}, App.~\ref{app:quenched}).\\
  $\bullet$ Validated on ETP ($T_{50},T_{80}$; $T_{90}$ diagnosed) and synthetic corridor / FrozenLake worlds.%
};

\node[boxdash, text width=5.50cm, minimum height=3.45cm, anchor=north east] (T4R) at (13.73cm, 0cm |- T4top) {%
  \textbf{Free-growth regime ($\alpha>0$)}\\[1pt]
  \textit{\tiny Theoretical predictions; not yet tested}\\[2pt]
  \raggedright
  $\bullet$ $M_{\rm open}(t)$ may stabilize or grow (pool balance across difficulty, App.~\ref{app:supplyproof},\ \ref{app:poolbalance}).\\
  $\bullet$ Harmonic-mean threshold $\alpha_c=H_{\rm s}/(b+H_{\rm s})$: self-regulated crowding ($M_{\rm open}^*\propto N$, Poisson-entry model) for $\alpha<\alpha_c$ vs.\ expanding hard-tilted pool for $\alpha>\alpha_c$ (clogging if $H_{\rm s}=0$).\\
  $\bullet$ Ceilings: search dilution $(Nt)^{1/(d+1)}$ (Eq.~\ref{eq:knowledgegrowth}), reachability bound (Prop.~\ref{prop:capacityclosure}), verifier cap $\Lambda_{\rm ver}p_{\rm pass}$ (App.~\ref{app:assumptions}).%
};

\node[tier, anchor=east] at ($(T4L.west)+(-.22cm,0)$) {Macroscopic\\regimes\\[-1pt]{\normalfont\tiny (Sec.~\ref{sec:scaling}, App.~\ref{app:predictionproofs})}};

\draw[bigar] (T3bot) -- (Split) -| (T4L.north);
\draw[bigar] (Split) -| (T4R.north);
\node[pill] at ($(Split)+(-2.95cm,0)$) {$\alpha=0$ (no posing)};
\node[pill] at ($(Split)+(2.95cm,0)$) {$\alpha>0$ (ongoing posing)};

\end{tikzpicture}
\caption{Structure of the model and roadmap to the main text and appendices. Solid boxes mark components tested empirically in this paper; dashed boxes mark components taken as given or predictions for the free-growth regime that are not yet tested experimentally.}
\label{fig:architecture}
\end{figure}

Each appendix supports one section of the main text, as mapped in Figure~\ref{fig:architecture}, and material not directly supporting a main-text statement has been omitted. Appendix~\ref{app:setting} states the philosophical setting and modeling assumptions, together with the scope limits of assumption~A1. Appendix~\ref{app:reference} specifies the microscopic model of Section~\ref{sec:model} in full, covering the read and write rules, phase-type distributions, reference agent, and verified-step reading of phases. Appendix~\ref{app:collectiveproofs} summarizes the nested closure hierarchy and control parameters before deriving the results of Section~\ref{sec:identification} (exact balances, phase elimination, the zeroth-order model, and the first-order response). Appendix~\ref{app:predictionproofs} proves the scaling laws of Section~\ref{sec:scaling} across both regimes: the reachability bound, supply-limited and research-limited growth, the $1/N$ collapse, search dilution, same-question races, and the pool balance across difficulty that links the fixed-pool regime ($\alpha=0$) and the free-growth regime ($\alpha>0$) in Appendix~\ref{app:poolbalance}. Finally, Appendix~\ref{app:validationdetails} reports the experiments of Section~\ref{sec:empirical}: single-agent fits, registered predictions, ETP scaling up to $256$ agents, algebra checks, corridor and FrozenLake tests, question-specific difficulty, and comparisons with simple predictors.

\section{Philosophical setting and modeling assumptions}
\label{app:setting}
\subsection{Setting}
\label{app:stance}\label{app:knowledge}
\textbf{Normal science.} The model describes normal science in the sense of \citet{kuhn1962}, where research proceeds within a taken-for-granted formal framework playing the role of Kuhn's paradigm. This framework provides a criterion for selecting problems assumed to have solutions and restricts both acceptable answers and the deductive steps leading to them. Solved problems accumulate and serve as premises for later derivations. Representing research as alternating questions and deductive moves has a precedent in \citet{hintikka1999}'s interrogative model of inquiry, which we cite as one historical precedent among several rather than as consensus.

\textbf{The community.} Here the research community is the unit that produces knowledge, and its collective output depends on how members allocate effort across problems \citep{kitcher1990,strevens2003,weisberg2009} and share results \citep{zollman2007}. Formal models of scientific communities follow a common method: they fix what each line of work can yield independently of researchers' beliefs, take choice rules as given, and evaluate the resulting collective outcome. We adopt the same approach. The hidden hypergraph of Section~\ref{sec:frontier} fixes which derivations are valid, agent behavior (summarized by phase-type distributions) is the given input, and growth of the shared record is the outcome. In the model, problems are the questions, solved problems are the established statements, and members of the community are the agents. The hidden hypergraph is a modeling device rather than an ontological claim about science, and it need not be enumerated or reconstructed. Formal proof libraries illustrate part of this structure: the dependency network of Lean's Mathlib records, for each declaration, the set of declarations used in its proof \citep{li2026mathlib}.

\textbf{Acceptance and derivability.} Belief-independence in the model holds only relative to a fixed formal framework defined by its axioms, rules, libraries, and verifier (empirical domains require their own evidential standards). Within that framework, whether a set of premises derives a statement does not depend on what anyone believes, which makes no claim about truth outside the framework. In \citet{carnap1950}'s distinction between questions internal to a framework and questions about the framework itself, only internal questions arise here. The hidden hypergraph therefore represents derivability within the framework, and the record's true and false labels mark conclusions accepted by the verifier. What research consists of, and how propositions ought to be justified, remain open questions in the philosophy of science. We state only the position adopted in our model. No step of the coarse-graining relies on truth outside the framework, and every collective variable is defined on the shared record. A stricter or looser verifier changes only the parameters of each agent's duration--outcome distribution, without changing the method.

Verification belongs to research: the verifier accepts or rejects each submitted derivation without introducing a separate verification activity or a separate node for the certificate. Sound verification and no retraction are modeling assumptions, so true and false labels are final. Following \citet{kuhn1962} and \citet{laudan1977}, who treat solved problems as the unit of scientific progress, the count $M$ in Eq.~\eqref{eq:publicprogress} tallies solved problems without weighting them by importance. In the public setting of Section~\ref{sec:identification}, every solved problem is one accepted result that is never retracted, so the number of solved problems equals the number of accepted results. With closure cascades, one result settles several questions and the two counts differ. In the Lean blueprint convention \citep{massot_leanblueprint}, true corresponds to \emph{proved} and undetermined to \emph{stated}.

\textbf{Expansion, not revision.} Belief revision theory distinguishes three operations \citep{alchourron1985}: expansion adds a new accepted result, contraction retracts an accepted result, and revision adds a conflicting result while removing whatever it contradicts. This paper studies expansion alone. As \citet{lakatos1976} shows through the history of Euler's polyhedron formula, counterexamples even in mathematics can force revisions of accepted proofs, definitions, and the underlying space of questions. \citet{kuhn1962} similarly separates the cumulative puzzle solving of normal science from conceptual revision during scientific revolutions. Although retraction could be added as another event type (removing a node together with all downstream results and updating agents that use it as a premise), contraction and revision belong to a different class of dynamics outside our scope. Assumption~A1 restricts our model to expansion.

\subsection{Modeling assumptions}
\label{app:assumptions}\label{sec:assumptions}
We fix a domain and statements of comparable granularity so that a direct derivation fits within one research action, including loading statements, reasoning, and verification. We make five assumptions. \textbf{A1 (verification).} An independent verifier accepts or rejects every submitted derivation, and accepted results are never retracted. \textbf{A2 (joint premises).} A fixed hidden hypergraph specifies which sets of premises jointly suffice for each statement. \textbf{A3 (conditional description).} How long an agent takes and whether it succeeds depend on the target and the record only through a few declared inputs, such as whether a premise set of the target is established, how many of those premises the agent holds, the size of the record, and the failure cases recorded on the target. \textbf{A4 (finite capacity).} An agent holds at most $C$ statements for immediate use and performs one action at a time. \textbf{A5 (visibility).} An agent sees the shared record and its own unpublished outputs.

Verification determines which outputs count as knowledge, premise sets link statements together, and finite time and capacity make the distribution of knowledge across agents consequential. Sharing can therefore change both what agents establish and how long they take. Because assumption~A1 requires reliable, embedded, non-retractable verification, all experiments in Section~\ref{sec:empirical} use automatically verifiable domains. Empirical sciences where verification is a separate, slow, fallible, or retractable process lie outside the scope of assumption~A1.

\paragraph{Scope limits of assumption A1.} Two quantitative scales mark where assumption~A1 breaks down without extending the model. First, if submissions share a single verifier that performs at most $\Lambda_{\rm ver}$ verifications per unit time, the growth rate is capped at $\Lambda_{\rm ver} p_{\rm pass}$ regardless of $N$ and $M_{\rm open}$. This imposes a hard ceiling even in the free-growth regime with an arbitrarily large pool of open questions. Second, let $\varepsilon_{\rm fp}$ be the fraction of accepted results that are invalid. Let $D$ count the questions a result settles directly or by deductive closure, including both proofs and refutations. In the dilute-error limit, if invalid results contaminate as many statements on average as a typical result settles, the expected number contaminated per accepted result is $\varepsilon_{\rm fp}\langle D\rangle$. On our ETP world, $\langle D\rangle\approx 7.4$ in the four single-agent campaigns, and a single counterexample table settled $104$ questions at once. In the free-growth regime without retraction, contaminated statements act as permanent catalysts and can compound superlinearly if reused as premises.
\section{The microscopic model in full}
\label{app:reference}\label{app:modeldetails}
This appendix gives the read and write rules of the model of Section~\ref{sec:model} that the main text leaves out, the definition of the phase-type distribution, and the reference agent. It ends with a reading of the phases as verified steps.

\subsection{Read and write rules}
\label{app:recordrules}\label{app:readwrite}\label{app:selectiondetails}\label{app:cooperationrules}
The hidden directed hypergraph $\mathcal H^\star=(V^\star,E^\star)$ is fixed and need not be finite. A simulator receives a finite hypergraph explicitly, while a real domain supplies an equivalent validity rule. Premises need not be known when a question is posed, and multiple incoming hyperedges into one statement represent alternative sufficient premise sets. A failure case is attached to a question rather than a node: it lists the statements loaded for that attempt without altering the question's label. The failure cases recorded on a question form its failure list. Agent $i$ observes $\mathcal O_i(t)=\mathcal H_t\cup h_i(t)$ and holds $K_i(t)\subseteq V(\mathcal O_i(t))$ with $|K_i(t)|\leq C$. Within each view, the true nodes form the least deductive closure of the true seeds under the recorded edges, and a node becomes false only through a verified refutation. Both labels are final. Nodes and edges carry canonical identities, so repeated publication does not increase $M$. Verification time is absorbed into the research duration $T$, while posed questions undergo only syntactic well-formedness and deduplication checks without verification.

Loading inserts an accessible statement into $K_i$. A full knowledge base first evicts an eligible statement, one that was not loaded in the current action. The loads of the current action are protected. If none is eligible, the load has no effect. When an action ends, this protection of its loads is released, and a newly established result enters the agent's knowledge base under the same capacity rule. Publication inserts nothing into other bases. With memory, $K_i$ persists between actions. Without memory, it is cleared and refilled at the start of the next action. In the public setting agents are coupled only through publication.

The campaign starts from a nonempty public set of seeds, whose statements are true initially. Open questions may be given at the start. At the start, private hypergraphs are empty and each base is a uniform random set of $\min(C,M_0)$ seeds. The parameters satisfy $N,C\geq1$ and $\sigma,\sigma_{\rm f}\in[0,1]$.

Each genuinely new output receives one Bernoulli publication decision when it is produced. The probability is $\sigma$ for a question, a verified derivation, or a refutation, and $\sigma_{\rm f}$ for a failure case. A negative decision leaves the output private. A positive decision publishes the output together with a private derivation chain that supports it. The chain contains one verified derivation for each premise established only in the agent's view, and continues down to public results. Where several derivations exist, a fixed ordering chooses one. The published statements and edges enter the shared record without duplicates. New premises enter as undetermined, and public true labels follow by deductive closure. Publication takes no time.

All affected deductive closures are then recomputed in a single update. Every ongoing research action whose target has become true or false in its agent's view is canceled without recording a failure case. The completing agent and any canceled agents immediately choose new actions. All other agents continue undisturbed. Simultaneous completions occur with probability zero. Each agent performs one action at a time, and we assume that the transition rates of the phase-type distributions are bounded. Only finitely many events then occur in any finite time interval.

\subsection{Phase-type distributions}
\label{app:eventconventions}
Consider a continuous-time Markov chain on a finite set of transient phases $\{1,\dots,K_{\rm ph}\}$, with one absorbing state per outcome $o$. A phase-type distribution with finitely many outcomes is the joint distribution of its absorption time and its absorbing state. It is specified by the initial phase distribution $\beta$, the $K_{\rm ph}\times K_{\rm ph}$ sub-generator $Q$ of transitions among phases (with $Q_{\phi\psi}\geq0$ for $\phi\neq\psi$ and negative diagonal), and the exit-rate vectors $\mathbf r_o\geq0$ into each outcome, which satisfy $\sum_o\mathbf r_o=-Q\mathbf1$ so that every phase is eventually absorbed. The duration $T$ is the absorption time, and the outcome $J$ is the absorbing state. For a research action the outcomes are a result, a rejected submission, and giving up, and $s=\mathbf r_{\rm result}$ gives the success exit rates of Section~\ref{sec:identification}. Since $\beta e^{Qt}$ is the row of phase probabilities at time $t$,
\begin{equation}
\begin{gathered}
 \Pr(T>t)=\beta e^{Qt}\mathbf1,\qquad
 f_o(t)=\beta e^{Qt}\mathbf r_o,\\
 \E[e^{-zT}\mathbf1_{\{J=o\}}]=\beta(z\mathbf I-Q)^{-1}\mathbf r_o,\qquad
 \E[T]=\beta(-Q)^{-1}\mathbf1,
\end{gathered}
 \label{eq:markedph}
\end{equation}
where $f_o$ is the density of ending at time $t$ with outcome $o$ and $\Pr(J=o)=\beta(-Q)^{-1}\mathbf r_o$ \citep{bladt2017}. A hyper-Erlang distribution is the special case in which the chain is a mixture of branches. Each branch is a series of identical exponential phases. Its last phase ends in a result with a probability of its own, and otherwise without one. At a fixed record the description is exact when the agent's pipeline has finitely many states with exponential holding times. For other agents it is a fitted approximation. Phase-type distributions are dense among joint distributions of a positive duration and finitely many outcomes.

\paragraph{Fixed initial delay.} Suppose an action waits for a fixed time $d$ before beginning the phases, and an independent cancellation clock of rate $\kappa$ runs throughout the action. The probability of reaching the first phase is $e^{-\kappa d}$. The two functionals of Eq.~\eqref{eq:lawfunctionals} become
\[
\begin{aligned}
 L_{\rm s}^{(d)}(\kappa)
   &=e^{-\kappa d}\beta(\kappa\mathbf I-Q)^{-1}s,\\
 \tau_{\rm R}^{(d)}(\kappa)
   &=\frac{1-e^{-\kappa d}}{\kappa}
     +e^{-\kappa d}\beta(\kappa\mathbf I-Q)^{-1}\mathbf 1.
\end{aligned}
\]
The first term in $\tau_{\rm R}^{(d)}$ is the mean time spent in the delay before cancellation or the start of the phases. The second is the mean time spent in the phases conditional on reaching them, weighted by the probability of doing so. At $\kappa=0$, the first term takes its limiting value $d$. Setting $d=0$ recovers Eq.~\eqref{eq:lawfunctionals}.

\subsection{The reference agent}
\label{app:referenceagent}
The \emph{reference agent} follows a fixed policy on a finite hypergraph. Its distribution of action duration and outcome is known exactly. Appendix~\ref{app:searchproof} derives its search-chain approximation, and Appendix~\ref{app:algebrachecks} checks the algebra against its simulation. The model does not assume this policy.

At each boundary between two actions the agent poses with probability $\alpha$ and researches otherwise. If no question is open, it poses. A posing action lasts an exponential time of mean $\tau_{\rm pose}$. With probability $\pi$, which is the yield $b$ of the reference agent while $A_i$ below is not empty, it then outputs one statement into $h_i$. The statement is drawn uniformly from the set $A_i$ of unrevealed statements adjacent to a held statement in $\mathcal H^\star$,
\[
 A_i=\{v\in V^\star\setminus V(\mathcal O_i):
       \exists(P,q)\in E^\star,\ v\in P\cup\{q\},\ (P\cup\{q\})\cap K_i\ne\emptyset\}.
\]
There is no output if $A_i$ is empty. This neighbor-posing rule is a stylized special case in which newly posed questions are drawn directly from statements sharing a hyperedge of $E^\star$ with held statements. We use it solely for the algebra checks in Appendix~\ref{app:algebrachecks}, not as a mechanistic model of how unmodified agents formulate questions.

Without memory, each action starts with a uniform set of $C$ established statements from the agent's view, or with all of them if fewer than $C$ are available. A research action takes a uniform open question $q$ in the agent's view as its target and searches. Loads occur at rate $\nu_{\rm s}$. With probability $\omega$ a load is a missing established premise of $q$. Otherwise it is a uniform established statement not held. If no missing premise is available, the directed load falls back to a uniform load. If no statement is available to load, nothing changes. A full knowledge base evicts a uniform statement not loaded in this action. The agent submits a candidate at rate $\mu$. A candidate is accepted with probability $p$ if the condition of Eq.~\eqref{eq:instancegate} holds, and is rejected otherwise. A rejected candidate ends the action with a failure case listing its loads. The agent gives up at rate $\gamma$. It does not submit while its loads lie within a visible failure case on $q$. A result adds $q$ to $K_i$. The protection of the loads is released first, and if the base is then full a uniform held statement is evicted. In domains that admit refutation, a third exit ends the action with a verified refutation of $q$.

\subsection{A reading of the phases: verified steps and perplexity}
\label{app:finestructure}
The phase-type distribution of Section~\ref{sec:interaction} needs no account of what the phases are. This appendix gives one account in which its parameters have a meaning. Sections~\ref{sec:identification} and~\ref{sec:scaling} use only $(\beta,Q,s)$ and hold whether or not this account applies.

\paragraph{Verified steps.} Suppose that a derivation of $q$ from the record consists of $n$ steps, and that the verifier accepts or rejects each step upon submission, retaining accepted steps. At step $k$, the agent submits candidates at rate $\mu_k$, and $p_k$ is the probability that a candidate is accepted and can still lead to $q$ (summed over all valid continuations). A rejected candidate leaves the agent at step $k$. If candidates are independent, the time spent at step $k$ is exponential with rate $r_k=\mu_kp_k$, giving a phase-type distribution with $n$ phases in series. Giving up at rate $\gamma_k$, or terminating on a rejected candidate, adds a failed exit from phase $k$.

\paragraph{Perplexity.} We call $\chi_k=1/p_k$ the effective number of choices at step $k$: an agent choosing uniformly among $\chi_k$ continuations, one of them acceptable, passes with the same probability. The perplexity of the agent on the derivation is the geometric mean
\[
 \bar\chi=\Bigl(\prod_{k=1}^n\chi_k\Bigr)^{1/n}
         =\exp\Bigl(-\frac1n\sum_{k=1}^n\ln p_k\Bigr).
\]
When each step has a single acceptable continuation, $p_k$ is the probability that the agent assigns to it. Then $\bar\chi$ is the perplexity of a language model on a reference text \citep{jelinek1977}, with steps in place of tokens. Suppose an agent writes all $n$ steps before any verification. It succeeds with probability $\prod_kp_k=\bar\chi^{-n}$, so its expected number of trials grows geometrically with $n$. With verification after each step the expected duration grows only as a sum. Without giving up,
\[
 \E[T]=\sum_{k=1}^n\theta_k,\qquad
 \operatorname{Var}(T)=\sum_{k=1}^n\theta_k^2,\qquad
 \theta_k=\frac{\chi_k}{\mu_k},
\]
where $\theta_k$ is the mean time spent at step $k$. The ratio $n_{\rm eff}=(\sum_k\theta_k)^2/\sum_k\theta_k^2$ lies between $1$ and $n$. It equals $n$ when all steps take equally long and approaches $1$ when one step dominates. The coefficient of variation of $T$ is $n_{\rm eff}^{-1/2}$.

\paragraph{Consequences for the collective variables.} The probability of a result under independent exponential cancellation at rate $\kappa$ is
\[
 L_{\rm s}(\kappa)=\prod_{k=1}^n\frac{1}{1+\kappa\theta_k}.
\]
For small $\kappa$ it is $1-\kappa\E[T]+O(\kappa^2)$. When competition is weak, only the sum of the $\theta_k$ matters, and the hardest steps set it. For large $\kappa$ it is $A\kappa^{-n}$ with $A=\prod_k\mu_k/\chi_k$, the constant of Appendix~\ref{app:crowdingproof}. Equation~\eqref{eq:crowdingproof} then reads
\[
 \lambda=N^{1/n}M_{\rm ready}^{(n-1)/n}\,\frac{\bar\mu}{\bar\chi},
 \qquad \bar\mu=\Bigl(\prod_{k=1}^n\mu_k\Bigr)^{1/n},
\]
and the first completion time of the race of Eq.~\eqref{eq:phaserace} is proportional to $\bar\chi/\bar\mu$. When agents crowd on the same questions, the growth rate is therefore inversely proportional to the perplexity, and the exponent $1/n$ is set by the number of steps. For the same mean duration, $L_{\rm s}(\kappa)$ lies between $e^{-\kappa\E[T]}$, approached for many equal steps, and $1/(1+\kappa\E[T])$ for one step. A derivation that is hard in one step keeps a chance of an early result, so additional agents help. A derivation that is long does not.

\paragraph{Where the verifications fall, and posing.} An agent that gets a basic step right with probability $p$ writes on average $p/(1-p)$ correct steps before its first error. This sets the length it can usefully write between two verifications, so a stronger agent has fewer phases on the same derivation. The steps between two public nodes are private to one action and are lost when the action is canceled or the agent gives up. Publishing an intermediate statement as an open question cuts the chain at that point. The two parts become separate questions that other agents can research, and the progress up to the cut is kept. In this sense posing sets the resolution at which derivations appear in the shared record. Likewise, the granularity of verification determines how many verified steps $n$ make up a derivation, directly altering the crowding exponent $1/n$ rather than only rescaling rate parameters.
\section{Derivations for Section~\ref{sec:identification}}
\label{app:collectiveproofs}\label{app:collectivebalances}\label{app:structurebalances}\label{app:phasebalance}
This appendix derives the coarse-grained dynamics of Section~\ref{sec:closedmodel}. For the zeroth-order model we work in the public setting of Section~\ref{sec:identification}, with $\sigma=\sigma_{\rm f}=1$. The phase-kept model lifts two restrictions of this setting: it allows refutations, as a second question class, and closure cascades. We assume non-explosion and finite moments, so that the balances hold in differential form.

\paragraph{Closure hierarchy and dimensionless control parameters.} To avoid reading ``zeroth'' and ``first'' order as a Taylor expansion in $\kappa$, the exact balance and the three levels of closure of Section~\ref{sec:identification} are nested as follows:
\begin{itemize}
\item \emph{Exact balance}, Eq.~\eqref{eq:growthbalance}: exact, but unclosed in the phase occupancies $X_{q\phi}$.
\item \emph{Phase-kept model and Poisson-entry model.} The phase-kept model uses mean occupancies to compute result rates and reassignments after closure cascades on ETP (Eq.~\eqref{eq:phasekept}, Section~\ref{sec:scalingtests}). The Poisson-entry model retains the ages of attempts on a question under an assumption of independent Poisson entries (Eq.~\eqref{eq:phasearrivalscaling}, Appendix~\ref{app:corridor}).
\item \emph{Zeroth-order model.} Equations~\eqref{eq:jumprates}--\eqref{eq:masterequation} use the stationary mean fluxes as Markov jump rates. The model accounts for all powers of $\kappa$ within a single attempt via $L_{\rm s}(\kappa)$ and $\tau_{\rm R}(\kappa)$, while omitting synchronized starts and cancellations from closure cascades. Its rates may differ from question to question (Eq.~\eqref{eq:jumprates}). Question-specific difficulty is lost only when one phase-type distribution is fitted per question class (Appendix~\ref{app:quenched}). With individual behavior independent of $N$, the $1/N$ collapse is exact in this model when cancellation is absent and approximate when $N\ll N^*$.
\item \emph{First-order linear response}, Eqs.~\eqref{eq:rateinputs}--\eqref{eq:relativeresponse} and~\eqref{eq:corrections}: local perturbation of the three baseline quantities $(\pi_q,\ell_q,\tau_q)$ for weak mechanisms that add no slow variable (Table~\ref{tab:assumptions}).
\end{itemize}

Four dimensionless control parameters govern when the stationary closures remain accurate:
\begin{itemize}
\item \emph{Cancellations per attempt}, $\kappa\tau\sim N/N^*$, which governs the competition onset.
\item \emph{Record drift per attempt}, $N\langle D\rangle/M_{\rm open}$, where $D$ counts all questions settled by one result. In a fixed pool $D=-\Delta M_{\rm open}$, whereas $M$ counts only true statements. This controls whether assumptions~(vi) and~(vii) of Appendix~\ref{app:baselinedetails} hold, that is, frozen inputs and phase relaxation; in the free-growth regime ($\alpha>0$), any slow drift of the posed-question difficulty distribution $\varphi(\xi)$ (Appendix~\ref{app:poolbalance}) as the record grows enters here as well.
\item \emph{Discrete jump fluctuation scale}, $\sqrt{\langle D^2\rangle/(\langle D\rangle M_{\rm open})}$, which reduces to $1/\sqrt{M_{\rm open}}$ when $D\equiv 1$. On our ETP world, large closure cascades raise this scale to $\approx 0.31$ (compared with $1/\sqrt{439}\approx 0.05$ when each result settles one question), so the fluctuations come mainly from closure cascades, not from Poisson counting noise.
\item \emph{Dispersion of question-specific difficulty} across open questions, which sets the gap of Eq.~\eqref{eq:quenchedjensen} between kept and redrawn difficulty when questions receive repeated attempts.
\end{itemize}

\subsection{Zeroth order: the baseline}
\label{app:baselinedetails}\label{app:closureremarks}\label{app:phasememory}

\paragraph{Assumptions.} The baseline rests on eight assumptions. (i)~Agents choose open questions uniformly. (ii)~They keep no memory between actions. (iii)~They use no failure lists. (iv)~At entry, an agent holds a uniform random set of $\min(C,M)$ public true statements, independent of its target. (v)~Other agents cancel an action at a rate $\kappa_q$ that does not depend on its phase. (vi)~The inputs of an action stay fixed while it runs. (vii)~After an initial transient, the phase occupancies relax faster than the inputs change. (viii)~All agents are alike. Table~\ref{tab:assumptions} states what relaxing each one does.

\paragraph{Exact starting point.} An agent researching $q$ in phase $\phi$ completes with a result at rate $s_{q\phi}$. Results on $q$ therefore appear at rate $\lambda_q=\sum_\phi X_{q\phi}s_{q\phi}$, and $\dd\E[M]/\dd t=\E[\lambda]$ with $\lambda=\sum_q\lambda_q$, Eq.~\eqref{eq:growthbalance}. This balance is exact but not closed because it depends on the phase occupancies $X_{q\phi}$, whose own balance is
\begin{equation}
 \frac{\dd}{\dd t}\E[X_a]=\E\bigl[X_aQ_a+U_a-\mathcal C_a\bigr],\qquad
  (\mathcal C_q)_\phi=X_{q\phi}\bigl(\lambda_q-s_{q\phi}\bigr).
 \label{eq:occupancies}
\end{equation}
Here $a$ is an action class (posing, research on a ready question, or research on a question that is not ready), $X_a$ holds its phase occupancies (the $X_{q\phi}$ for research on $q$), $Q_a$ gives its internal transitions, $U_a$ the entries into new actions (in this appendix the start of a posing action also counts as an entry), and $\mathcal C_a$ the cancellations. A success from any phase of $q$ cancels every other agent researching $q$, so an agent in phase $\phi$ is canceled at rate $\lambda_q-s_{q\phi}$. The product $X_{q\phi}(\lambda_q-s_{q\phi})$ couples the occupancies of different agents, and the entry rates depend on the record. Neither is a function of $M$, $M_{\rm open}$, and $M_{\rm ready}$ alone.

\paragraph{Eliminating the phases.} Under (v)--(vii), first take a common phase-type distribution and a common cancellation rate within each of three classes. The classes are posing, research on a ready question ($\mathrm R$) and research on a question that is not ready ($\mathrm U$). Class $a$ has the sub-generator $Q_a$, the initial phase distribution $\beta_a$ and the exit rates $\mathbf r_a=-Q_a\mathbf 1$ of its phase-type distribution. Class $\mathrm R$ also has the success exits $s_{\rm R}$. Replace the pair term by independent cancellation, $\E[X_{q\phi}(\lambda_q-s_{q\phi})]\to x_{q\phi}\kappa_q$. The mean occupancies $x_a=\E[X_a]$ then obey the linear system
\begin{equation}
 \dot x_a=x_a(Q_a-\kappa_a\mathbf I)+\lambda^{\rm in}_a\beta_a,\qquad
 \lambda^{\rm in}_a=\pi_a\sum_bx_b(\mathbf r_b+\kappa_b\mathbf1),\qquad
 \lambda=x_{\rm R}s_{\rm R},
 \label{eq:phasekinetics}
\end{equation}
with $\kappa_{\rm pose}=\kappa_{\rm U}=0$. The entry probabilities are $\pi_{\rm pose}=\alpha$, $\pi_{\rm R}=(1-\alpha)\rho$ and $\pi_{\rm U}=(1-\alpha)(1-\rho)$, where $\rho=M_{\rm ready}/M_{\rm open}$. Variation of constants solves the system. Multiplying the solution by $s_{\rm R}$ gives the growth rate as a memory of past entries,
\begin{equation}
 \lambda(t)=x_{\rm R}(0)e^{(Q_{\rm R}-\kappa\mathbf I)t}s_{\rm R}
   +\int_0^t\lambda^{\rm in}_{\rm R}(u)\,k(t-u)\,\dd u,\qquad
 k(u)=\beta_{\rm R}e^{(Q_{\rm R}-\kappa\mathbf I)u}s_{\rm R}.
 \label{eq:successkernel}
\end{equation}
The integral of the kernel is the success probability per entry $L_{\rm s}(\kappa)=\beta_{\rm R}(\kappa\mathbf I-Q_{\rm R})^{-1}s_{\rm R}$. The mean occupation time is $\tau_{\rm R}(\kappa)=\beta_{\rm R}(\kappa\mathbf I-Q_{\rm R})^{-1}\mathbf 1$. These are the two functionals of Eq.~\eqref{eq:lawfunctionals}. When the entries change slowly compared with the kernel, assumption (vii), the occupancies are stationary, $x_a=\lambda^{\rm in}_a\beta_a(\kappa_a\mathbf I-Q_a)^{-1}$. Then $x_a\mathbf 1=\lambda^{\rm in}_a\tau_a$ and $\lambda=\lambda^{\rm in}_{\rm R}L_{\rm s}(\kappa)$. The phases are gone, and the phase-type distribution enters only through $L_{\rm s}$ and the mean times. For weak competition, $L_{\rm s}(\kappa)=q_{\rm s}-\kappa\,\E[T\mathbf 1_{\{J=\mathrm{result}\}}]+O(\kappa^2)$ and $\tau_{\rm R}(\kappa)=\E[T]-\kappa\,\E[T^2]/2+O(\kappa^2)$, with $q_{\rm s}$ the success probability of one action. For heterogeneous questions, retain a separate class for each phase-type distribution and cancellation rate and sum their success kernels.

\paragraph{Closing the entries.} At a fixed record, each agent starts a new action whenever its current action ends. Under (i)--(iv) and (viii), it poses with probability $\alpha$ and otherwise chooses an open question uniformly. In the stationary approximation, the mean entry rate of each agent is $1/\bar\tau$. Summing over agents gives the total entry rate $N/\bar\tau$. The mean action duration is $\bar\tau=\alpha\tau_{\rm pose}+(1-\alpha)M_{\rm open}^{-1}\sum_q\tau_q$. Uniform choice gives each open question the entry rate $\lambda^{\rm in}_q=N(1-\alpha)/(\bar\tau M_{\rm open})$. Each entry succeeds with $L_{{\rm s},q}(\kappa_q)$ averaged over the knowledge held at entry. Under (iv) the number $j_0$ of premises held at entry from an established premise set of $k$ statements is hypergeometric. With $h=\min(C,M)$, the whole premise set is held with probability
\begin{equation}
 \chi_q=\begin{cases}
 \displaystyle\frac{\binom{M-k}{h-k}}{\binom Mh}=\frac{(h)_k}{(M)_k},& k\leq h,\\
  0,&k>h.
 \end{cases}
 \label{eq:massaction}
\end{equation}
Several premise sets combine as a union. The cancellation rate of an agent researching $q$ is the combined success rate of the $N-1$ other agents on $q$. The mean action duration depends on this rate, so the two are solved together,
\begin{equation}
 \bar\tau=\alpha\tau_{\rm pose}
  +\frac{1-\alpha}{M_{\rm open}}\sum_{q\ \mathrm{open}}\tau_q(\kappa_q;Z),
 \qquad \kappa_q\simeq\frac{N-1}{N}W(Z\to Z^{+q}),
 \label{eq:baselinecycles}
\end{equation}
with $\kappa_q=0$ on questions that are not ready. When no question is open, use $\alpha=1$ and $\bar\tau=\tau_{\rm pose}$ at this boundary. The posing kernel $p^{\rm pose}_u$ is the probability that one posing action outputs $u$. For the reference agent it is the average of $\pi\mathbf 1\{u\in A_i\}/|A_i|$ over the knowledge held at entry, with zero contribution from an empty $A_i$. Multiplying entry rate by success probability per entry gives the rates of Eq.~\eqref{eq:jumprates}. For any function $f$ of the record,
\begin{equation}
 (\mathcal L_Zf)(Z)=\sum_{Z'}W(Z\to Z')\bigl[f(Z')-f(Z)\bigr],
 \label{eq:recordgenerator}
\end{equation}
where $Z'$ runs over $Z^{+q}$ and $Z^{+u}$. This is the generator of the master equation~\eqref{eq:masterequation}. Readiness is recomputed from the hidden hypergraph after every jump. When all ready questions share one phase-type distribution and one cancellation rate $\kappa$, the growth rate per agent is
\begin{equation}
 \frac{\lambda}{N}=\frac{(1-\alpha)\rho L_{\rm s}(\kappa)}{\bar\tau},\qquad
 \bar\tau=\alpha\tau_{\rm pose}+(1-\alpha)
              \bigl[\rho\,\tau_{\rm R}(\kappa)+(1-\rho)\tau_{\rm U}\bigr].
 \label{eq:markedthroughput}
\end{equation}
The first expression is the rate of entries into ready questions times the success probability per entry. With $\kappa\simeq(N-1)\lambda/(NM_{\rm ready})$ the counts obey $\dd M/\dd t=\lambda$ and $\dd M_{\rm open}/\dd t=N\alpha b/\bar\tau-\lambda$, where $b$ is the probability that a posing action yields a question. These deterministic equations need two more things. The first is a closure of $\rho$ and $b$ on the counts. The second is a concentration argument \citep{kurtz1970}, which the growing hypergraph does not supply.

\paragraph{Keeping the phases.} Two situations violate assumption (vii). All agents start together at $t=0$, and a single result can settle several questions through deductive closure, causing many agents to restart together. As in ETP, suppose that no new questions are posed and every open question is ready. Let $M_c(t)$ count the open questions of class $c$ and let $x_c(t)$ be the row vector of mean phase occupancies in that class. The exit-rate vectors for successful and unsuccessful attempts are $s_c$ and $g_c=-Q_c\mathbf 1-s_c$, respectively. Attempts end naturally at the total rate
\[
 r(t)=\sum_c x_c(t)(s_c+g_c).
\]
Each agent then starts a new attempt on a uniformly chosen open question. Between changes of the record, the entry rate into class $c$ is therefore
\[
 \lambda^{\rm in}_c(t)=p_c(t)\,r(t),\qquad p_c(t)=\frac{M_c(t)}{M_{\rm open}(t)}.
\]

\paragraph{Initial delay.} For $d_c>0$, let $y_c(t,u)\,\dd u$ denote the mean number of agents that have spent between $u$ and $u+\dd u$ in the initial delay of class $c$. Between results, the elapsed time $u$ increases at unit speed. The density therefore obeys
\[
 \frac{\partial y_c}{\partial t}+\frac{\partial y_c}{\partial u}=0
 \quad (0<u<d_c),\qquad
 y_c(t,0)=\lambda^{\rm in}_c(t),\qquad a_c(t)=y_c(t,d_c^-).
\]
Thus $\lambda^{\rm in}_c$ counts entries, the starts of attempts, and $a_c$ counts the agents that complete the delay and begin the phases of Eq.~\eqref{eq:phasekept}. The mean number of agents still in the delay is $B_c(t)=\int_{[0,d_c)}y_c(t,u)\,\dd u$. For $d_c=0$, $B_c=0$ and $a_c=\lambda^{\rm in}_c$.

A simultaneous start of $w$ agents in class $c$ adds a point mass $w\delta(u)$ to the delay distribution. When this cohort reaches $u=d_c$, its surviving mass begins the phases in proportions $\beta_c$. Accordingly, the density and boundary fluxes above may contain impulses. For $d_c=0$ the batch adds $w\beta_c$ directly to $x_c$. We initialize the system by starting $Np_c(0)$ agents in each class in this mean-field description.

\paragraph{Record transitions and reassignment.} A result occurs at rate $\lambda(t)=\sum_c x_c(t)s_c$. Its class is chosen with probability $x_cs_c/\lambda$, and its target is chosen uniformly among the open questions of that class. We then update the record and recompute all labels by deductive closure. In ETP, the classes are true and false questions, and a refutation adds a counterexample table drawn uniformly among the smallest-order tables of a fixed pool that refute the question. The pool is fixed when the world is built. It contains all tables of order two and three, the finite tables recorded in the ETP project \citep{bolan2025equational}, tables found by an automated search, and their transposes.

Let superscripts $-$ and $+$ denote values immediately before and after a record transition. Suppose the result settles $D_c$ of the $M_c^-$ open questions in class $c$. Under uniform allocation within each class, we remove the same fraction $f_c$ from every phase and every cohort still in the delay. The total number $R$ to be reassigned is
\[
 f_c=\frac{D_c}{M_c^-},\qquad
 R=\sum_c f_c\bigl(x_c^-\mathbf 1+B_c^-\bigr),
\]
where $f_c=0$ for an empty class. If no open questions remain, the campaign ends. Otherwise we compute $p_c^+$ from the remaining open questions. For $d_c>0$, the update is
\[
 x_c^+=(1-f_c)x_c^-,\qquad
 y_c^+(u)=(1-f_c)y_c^-(u)+p_c^+R\,\delta(u).
\]
For $d_c=0$, reassigned agents begin the phases immediately, giving
\[
 x_c^+=(1-f_c)x_c^-+p_c^+R\,\beta_c.
\]
The continuous outflow $r(t)$ already includes both successful and unsuccessful completions. We therefore add no separate agent for the result that triggered the transition. While questions remain open, these rules conserve the total number of agents,
\[
 \sum_c\bigl[x_c(t)\mathbf 1+B_c(t)\bigr]=N.
\]
We integrate the phase occupancies by forward Euler with a time step of $0.25$~s and represent each fixed delay by a queue of cohorts advanced by one time step at each update.

\paragraph{When mean occupancies give the exact rate.} Consider a single question that remains open until the first success. Suppose attempts start according to an externally prescribed Poisson process of intensity $\lambda^{\rm in}(u)$, with independent duration--outcome pairs drawn from the same distribution. An attempt started at $u$ would produce a result at $u+T$ if $J$ is a result. By the marking theorem for Poisson processes \citep{kingman1993}, these potential result times form a Poisson process. Conditional on the question still being open at $t$, the phase occupancies are independent Poisson variables. For a fixed delay $d$, their means and the result intensity are
\[
 x(t)=\int_0^{(t-d)_+} \lambda^{\rm in}(u)\,\beta e^{Q(t-d-u)}\,\dd u,\qquad
 \eta(t)=x(t)s,
\]
where $(t-d)_+=\max(t-d,0)$. Thus the mean occupancies give the exact conditional intensity in this single-question model.

In a finite population, the shared record and the fixed number of agents couple the start times of attempts. Simultaneous starts and restarts introduce further correlations. We therefore treat Eq.~\eqref{eq:phasekept} together with the reassignment rules above as a mean-field approximation to the microscopic dynamics. To gauge the discrepancy, we simulated $N$ individual agents under identical distributions and rules ($400$ campaigns per $N$ from $1$ to $256$). The medians of $T_{50}$, $T_{80}$, and $T_{90}$ from Eq.~\eqref{eq:phasekept} lie within $0.95$ to $1.04$ times the simulation medians. At $N=1$, the means differ more ($15\%$ on $T_{50}$) because a single agent's results are separated by at least one full attempt.

\subsection{First order: the effect of each dropped mechanism}
\label{app:corrections}
Suppose that a mechanism dropped by the baseline is weak and adds no slow variable. Such a mechanism then changes only the three quantities of a question: the probability $\pi_q$ that an entering agent chooses it, its success probability per entry $\ell_q=L_{{\rm s},q}(\kappa_q)$, and its mean occupation time $\tau_q$. Applied with these quantities, the renewal argument that closes the entries (Appendix~\ref{app:baselinedetails}) gives Eq.~\eqref{eq:rateinputs}. Differentiating $\log\lambda$ at fixed $N$ and $\alpha$ (with the posing kernel fixed) and multiplying by the baseline rate $\lambda_0$ gives the linear response
\begin{equation}
 \delta\lambda=\frac{N(1-\alpha)}{\bar\tau_0}\sum_q\bigl(\ell_q^{(0)}\,\delta\pi_q+\pi_q^{(0)}\,\delta\ell_q\bigr)
   -\frac{\lambda_0}{\bar\tau_0}\,\delta\bar\tau,\qquad
 \delta\bar\tau=(1-\alpha)\sum_q\bigl(\tau_q^{(0)}\delta\pi_q+\pi_q^{(0)}\delta\tau_q\bigr),
 \label{eq:corrections}
\end{equation}
where the superscript $0$ marks the baseline. The first term is the change in results per action. The second is the cost of time: a mechanism that raises success but lengthens actions can lower $\lambda$. A mechanism whose effect is not small, or that adds a variable outliving one action, extends the state $Z$ instead. A mechanism that breaks the separation of time scales requires the phases of Eq.~\eqref{eq:phasekinetics}. Table~\ref{tab:assumptions} lists the cases. The coefficients follow.

\paragraph{Competition and the restart index.}\label{app:restartproof} Cancellation enters $\ell_q$ and $\tau_q$ through $\kappa_q$, giving to first order $\delta\ell_q=-\kappa_q\E[T\mathbf 1_{\{J=\mathrm{result}\}}]$ and $\delta\tau_q=-\kappa_q\E[T^2]/2$. For questions of equal difficulty,
\begin{equation}
 \left.\partial_\kappa\log \lambda\right|_{\kappa=0}
 =\frac{(1-\alpha)\rho}{\bar\tau_0}\,\frac{\E[T^2]}{2}-\tau_{\rm s},
 \qquad \tau_{\rm s}=\E[T\mid J=\mathrm{result}],
 \label{eq:restartcriterion}
\end{equation}
where $\bar\tau_0$ is the mean action duration without cancellation. Cancellation helps only when the mean remaining duration of an action seen at a random moment exceeds the mean duration of a successful action, which is the restart criterion \citep{reuveni2016,pal2017} generalized to marked outcomes. When $\rho=1$ and $\alpha=0$, its sign is that of $\Phi-1$ with the restart index $\Phi=\E[T^2]/(2\,\E[T]\,\tau_{\rm s})$. The outcome mark matters: taking $\beta=(1/2,1/2)$ and $Q=\operatorname{diag}(-1,-4)$, success from the slow branch ($s=(1,0)^\top$) yields slope $-3/20$, while success from the fast branch ($s=(0,4)^\top$) yields $3/5$, even though both phase-type distributions share the same duration distribution and overall success probability. Since $\kappa_q\propto N-1$, Eq.~\eqref{eq:restartcriterion} gives the first-order departure from the $1/N$ collapse of Appendix~\ref{app:scalingproof}.

\paragraph{Target policy, failure lists, memory.}\label{app:memoryproof} A policy that chooses $q$ with probability $w_q$ gives $\delta\pi_q=w_q-1/M_{\rm open}$. It also moves $\bar\tau$ when durations differ across questions. Failure lists move $\ell_q$ from the lower toward the upper bound of Eq.~\eqref{eq:negknowledge} and can lengthen $\tau_q$. Both effects are computed from the search chain of Appendix~\ref{app:searchproof} with candidate submissions suppressed. The write rates of failure lists carry the factor $N$, so the lists change the prefactor of the growth curve but not the $1/N$ collapse. Memory across actions makes the knowledge held at entry lag the record. Consider a simplified model with a fixed record of $M>C$ results, full bases, loads at rate $\nu$ per agent and uniform eviction. The mean holding fraction $a_v$ of a result, the share of agents that hold it, obeys
\begin{equation}
 \dot a_v=\nu\frac{1-a_v}{M-C}-\nu\frac{a_v}{C},\qquad
 a_v(t)=\frac CM+\Bigl(a_v(0)-\frac CM\Bigr)e^{-t/T_K},\qquad
  T_K=\frac{C(M-C)}{\nu M}.
 \label{eq:knowledgefield}
\end{equation}
The distribution of $j_0$ at entry is therefore shifted by the holding deficit of recent results, and $\ell_q$ and $\tau_q$ change by the corresponding averages of the conditional phase-type distribution.

\begin{table}[!tbp]
\centering\scriptsize\setlength{\tabcolsep}{3pt}
\caption{Assumptions of the baseline and what relaxing each one does. A small violation moves the quantities $\pi_q$, $\ell_q$, $\tau_q$ of Eq.~\eqref{eq:rateinputs} and acts through Eq.~\eqref{eq:corrections}. A violation that adds a slow variable extends the state $Z$. The first row is the public setting of Section~\ref{sec:identification}. The others are assumptions (i)--(viii) of Appendix~\ref{app:baselinedetails}.}
\label{tab:assumptions}
\begin{tabularx}{\textwidth}{@{}>{\raggedright\arraybackslash}p{2.2cm}>{\raggedright\arraybackslash}p{2.5cm}>{\raggedright\arraybackslash}p{2.1cm}>{\raggedright\arraybackslash}X@{}}
\toprule
Assumption & Quantity moved & State extended & Effect when relaxed \\
\midrule
Public setting: all outputs public, true premises only, no refutation, closure cascades, or pooling
 & publication changes available premises, cancellation and the phase-type distributions in each agent's view
 & yes when private knowledge affects future actions
 & private outputs: rates depend on who knows which results or failure cases, and a quantitative closure is not derived; refutations and closure cascades are kept by the phase-kept model, Eq.~\eqref{eq:phasekept} \\ \addlinespace[3pt]
(i)~Uniform choice of open questions
 & $\pi_q$, and $\bar\tau$ if durations differ
 & no
 & first order, Eq.~\eqref{eq:corrections}; correlated choice also raises cancellation \\ \addlinespace[3pt]
(ii)~No memory across actions
 & $\ell_q,\tau_q$, via the knowledge held at entry & yes if it relaxes slowly: $a_v$ of Eq.~\eqref{eq:knowledgefield} & the knowledge held at entry changes the averages of the conditional phase-type distribution \\ \addlinespace[3pt]
(iii)~No failure lists
 & $\ell_q$, up to the bound of Eq.~\eqref{eq:negknowledge}; $\tau_q$ can grow
 & yes: the failure cases recorded on each question & first order while $q$ has few lists; longer actions can lower $\lambda$ \\ \addlinespace[3pt]
(iv)~Knowledge held at entry uniform and independent of the target & $\ell_q,\tau_q$, via the knowledge held at entry
 & no
 & biased by memory; premises shared among a group of agents would add a slow variable (not modeled) \\ \addlinespace[3pt]
(v)~Independent, phase-blind cancellation
 & $\ell_q,\tau_q$, via cancellation
 & no, unless many attempts start together
 & first order: the restart index, Eq.~\eqref{eq:restartcriterion}; same-question race: first completion time $\propto m^{-1/n}$, total agent time $\propto m^{(n-1)/n}$, Eq.~\eqref{eq:phaserace} \\ \addlinespace[3pt]
(vi)~Inputs frozen during an action
 & the phase-type distribution itself, e.g.\ a question becoming ready mid-search
 & only for fast changes: the phase occupancies of Eq.~\eqref{eq:phasekinetics}, with transfers
 & the phase-type distribution must respond to changes in its inputs \\ \addlinespace[3pt]
(vii)~Fast relaxation of phase occupancies
 & none; rates depend on past entries
 & only for sudden changes: the phases, or the kernel of Eq.~\eqref{eq:successkernel}
 & a synchronized start or a sudden change requires the phase dynamics or the kernel \\ \addlinespace[3pt]
(viii)~Identical agents
 & $\pi_q,\ell_q,\tau_q$ per agent type
 & no
 & not derived \\
\bottomrule
\end{tabularx}
\end{table}

\subsection{Comparison model}
\label{app:comparisonmodels}
Suppose that every statement were revealed, that no agent competed for a question, and that each premise set $P\to q$ took an independent positive delay $D_{Pq}$ from the moment its premises are established. The establishment times would then satisfy $t_q=\min_{P\to q}\{\max_{v\in P}t_v+D_{Pq}\}$ with $t_{\rm seed}=0$. This is an AND--OR growth recursion. For single premises it is first-passage percolation. It is a comparison model, not a consequence of the zeroth-order model, whose delays are neither independent nor stationary. No universal fluctuation class follows from either model.
\clearpage
\section{Derivations for Section~\ref{sec:scaling}}
\label{app:predictionproofs}
This appendix derives the reachability bound, supply-limited and research-limited growth, the $1/N$ collapse, the growth laws of the search chain, the crowding law, and the pool balance across difficulty.

\subsection{Reachability bound}
\label{app:structuralproofs}
The reachability bound used in Section~\ref{sec:correspondence} is the following.
\begin{proposition}[Capacity-constrained reachability]
\label{prop:capacityclosure}
In the public setting, let $E^\star_C$ be the hyperedges of at most $C$ premises, $S_0$ the set of seeds and $\mathcal T_t$ the set of established statements in the shared record. Write $\operatorname{cl}_{E^\star_C}(S_0)$ for the least set that contains $S_0$ and is closed under the hyperedges of $E^\star_C$. Then $\mathcal T_t\subseteq\operatorname{cl}_{E^\star_C}(S_0)$ and $M(t)\le|\operatorname{cl}_{E^\star_C}(S_0)|$ for every $N$. Pooling the bases of at most $N_{\rm pool}$ agents would replace $C$ by $N_{\rm pool}C$.
\end{proposition}
For $A\subseteq V^\star$, define the inflationary map
\[
 \Phi_C(A)=A\cup\{q:\exists(P,q)\in E^\star_C,\ P\subseteq A\}.
\]
Each hyperedge of $E^\star_C$ has at most $C$ premises, so the union of the iterates $\Phi_C^{j}(S_0)$, $j\geq0$, is the least closed set containing $S_0$. In the public setting every new establishment uses a recorded edge with $P\subseteq K_i\subseteq\mathcal T_{t-}$ and $|P|\leq C$. Induction over events proves Proposition~\ref{prop:capacityclosure}.

\subsection{Supply-limited and research-limited growth}
\label{app:supplyproof}
Every result establishes a question that was open initially or posed later, so the long-run growth rate cannot exceed the rate of posed questions within the reachability bound of Appendix~\ref{app:structuralproofs}. Freeze three quantities: the posing yield $b$, the solvable fraction $f_{\rm solv}$, and a common uncanceled success probability $q_{\rm s}=L_{\rm s}(0)$. The supply is then $N\alpha bf_{\rm solv}/\bar\tau$, and the research-limited rate is $N(1-\alpha)q_{\rm s}/\bar\tau$. If research keeps up with the supply when supply is limiting, and effort concentrates on ready questions when research is limiting, then
\begin{equation}
 \frac{\lambda}{N}\simeq\frac{1}{\bar\tau}
 \min\{\alpha b f_{\rm solv},\ (1-\alpha)q_{\rm s}\}.
 \label{eq:supplylimit}
\end{equation}
The two rates match at $\alpha^*=q_{\rm s}/(bf_{\rm solv}+q_{\rm s})$. The threshold $\alpha^*$ is valid only under these two conditions. Uniform target choice does not by itself ensure them. State-dependent readiness and action durations also move the actual optimum. In a fixed pool that needs no new questions, $\alpha=0$ is best. Eq.~\eqref{eq:supplylimit} and $\alpha^*$ hold when all solvable questions share a single success probability $q_{\rm s}$. Under uniform target choice, Appendix~\ref{app:poolbalance} shows that the pool stays bounded only for $\alpha\le\alpha_c$. When every posed question is solvable and all share $q_{\rm s}$, $\alpha_c=\alpha^*$. Heterogeneous question classes $\xi$ lower $\alpha_c$ to a harmonic-mean threshold, and any unsolvable fraction gives $\alpha_c=0$.

\subsection{The \texorpdfstring{$1/N$}{1/N} collapse, completion times, and equal total agent time}
\label{app:scalingproof}
Let $\mathcal L_N$ be the generator of Eq.~\eqref{eq:recordgenerator} with $N$ agents. Under the baseline with $\kappa_q=0$, four quantities do not depend on $N$: the knowledge held at entry, the target choice $1/M_{\rm open}$, the posing kernel, and the mean action duration $\bar\tau$. Every rate is therefore $N$ times its value for one agent, and $\mathcal L_N=N\mathcal L_1$. The process with $N$ agents therefore has the same jump chain as the process with one agent, and each of its waiting times is shorter by the factor $N$. From the same initial record, the distribution of $(Z_N(t))_{t\geq0}$ is the distribution of $(Z_1(Nt))_{t\geq0}$. This is Eq.~\eqref{eq:linearspeedup} for $M$, a function of $Z$. The time to establish $L$ new statements,
\begin{equation}
 T^{(N)}_L=\inf\{t:M_N(t)-M(0)\geq L\},
 \label{eq:mainmetrics}
\end{equation}
is a functional of the path. In the fixed-pool regime of the public setting it is the completion time of Section~\ref{sec:scaling}. Hence $T^{(N)}_L\overset d=T^{(1)}_L/N$. This includes the event $T_L=\infty$, whose probability does not depend on $N$. Define the mean increment $m_N(t)=\E[M_N(t)-M(0)]$. At equal total agent time $B=Nt$, $m_N(B/N)=\E[M_1(B)-M(0)]=m_1(B)$, so the difference $\Gamma_N(B):=m_N(B/N)-m_1(B)$ is zero.

The equality in law holds for the entire record trajectory of the zeroth-order process. To see why stationary phase occupancies alone are insufficient in the microscopic model, consider an agent that repeatedly completes two successive exponential phases, each of rate $\mu$, producing one result per cycle. At stationarity the agent is equally likely to occupy either phase. The probability of no result in the next interval of length $t$ is therefore
\[
 S(t)=e^{-\mu t}\left(1+\frac{\mu t}{2}\right).
\]
For $N$ independent agents this probability is $S(t)^N$. For one agent observed for time $Nt$ it is $S(Nt)$. The two differ for $N>1$ and $t>0$, although the stationary mean result rate of the group is $N\mu/2$.

Two mechanisms can break $\mathcal L_N=N\mathcal L_1$ in the record model. The first is a cancellation rate $\kappa_q>0$, which depends on $N-1$. The second is a lag of the knowledge held at entry behind the record. With more agents the record moves further within the relaxation time $T_K$ of Appendix~\ref{app:memoryproof}, since $\lambda\propto N$. Failure lists retained in $Z$ with their write rates keep the identity. This is because their rates carry the same factor $N$ and their effect on the phase-type distribution does not depend on $N$.

\paragraph{Computing the competition onset from a phase-type distribution.} For a ready question with phase-type distribution $(\beta,Q,s)$, write $q_{\rm s}=\beta(-Q)^{-1}s>0$ and $\tau=\beta(-Q)^{-1}\mathbf1$ for its success probability and mean uncanceled duration. At fixed inputs, uniform target choice and weak competition give the success rate of the other agents on this question as
\[
 \kappa\simeq
 \frac{(N-1)(1-\alpha)q_{\rm s}}{\bar\tau_0M_{\rm open}},\qquad
 \bar\tau_0=\alpha\tau_{\rm pose}
 +(1-\alpha)\bigl[\rho\tau+(1-\rho)\tau_{\rm U}\bigr],
\]
where ready questions share the same phase-type distribution and $\rho=M_{\rm ready}/M_{\rm open}$. For $(1-\alpha)\rho>0$, setting the cancellations per attempt $\kappa\tau$ to one defines the estimate
\begin{equation}
 N^*-1\simeq
 \frac{M_{\rm ready}\bar\tau_0}
 {(1-\alpha)\rho q_{\rm s}\tau}.
 \label{eq:phcompetitionscale}
\end{equation}
For $\alpha=0$ and $\rho=1$, $\bar\tau_0=\tau$, so this reduces to $N^*-1\simeq M_{\rm ready}/q_{\rm s}$. Neglecting the one-agent correction gives the expression in the main text. Multiplying all rates of the phase-type distribution by the same factor changes $\tau$ but not this research-only estimate of $N^*$. The domain must still supply $M_{\rm ready}$. The phase-type distribution alone does not determine the competition onset. This criterion measures exposure to cancellation, not a guaranteed bend in the curve of completion times against $N$. Its effect depends on the duration--outcome distribution and on changes in the record.

\subsection{Sequential search, dilution and directed search}
\label{app:searchproof}
Consider the reference agent on a ready target with one premise set of $k\leq C$ statements, of which $j_0$ are held at entry. Suppose that the record is much larger than the loads of one action and that loads evict no held premise. The research action is then a chain whose phase counts the premises held. The next premise is found at rate $a_j=\nu_{\rm s}[\omega+(1-\omega)(k-j)/U]$, where $\omega$ is the probability that a load is a missing premise and $U$ the number of visible results not held. Candidates are submitted at rate $\mu$, and the agent gives up at rate $\gamma$.
\begin{proposition}[Search as a sequential chain]
\label{prop:searchchain}
For this chain, without failure lists and with independent cancellation at rate $\kappa$,
\begin{equation}
 L_{\rm s}(\kappa)=\frac{p\mu}{\mu+\gamma+\kappa}
   \prod_{j=j_0}^{k-1}\frac{a_j}{a_j+\mu+\gamma+\kappa}.
 \label{eq:searchtransform}
\end{equation}
For fixed positive rates and $j_0=0$, blind search ($\omega=0$) gives $L_{\rm s}(0)=\Theta(M^{-k})$. Under the same conditions, directed search ($\omega>0$) gives a lower bound that does not depend on the record size, Eq.~\eqref{eq:directedbound}.
\end{proposition}
To leading order in the number of loads over $M$, the chain is Markov without failure lists. Its sub-generator has $Q_{jj}=-(a_j+\mu+\gamma)$ and $Q_{j,j+1}=a_j$ for $j<k$, and $Q_{kk}=-(\mu+\gamma)$. The success exit rates are $s_k=p\mu$ and zero elsewhere. For $j<k$ the failed exits have rate $\mu+\gamma$, from a rejected candidate or from giving up. At $k$ the rate is $(1-p)\mu+\gamma$. Starting in phase $j$, let $b_j(z)=\E_j[e^{-zT}\mathbf1_{\rm result}]$. Competing exponential clocks give
\[
 b_k(z)=\frac{p\mu}{\mu+\gamma+z},\qquad
  b_j(z)=\frac{a_j}{a_j+\mu+\gamma+z}\,b_{j+1}(z).
\]
Iteration proves Eq.~\eqref{eq:searchtransform}, and $z=\kappa$ implements independent cancellation. The mean uncanceled durations obey $\tau_k=1/(\mu+\gamma)$ and $\tau_j=[1+a_j\tau_{j+1}]/(a_j+\mu+\gamma)$. They supply the durations in Eq.~\eqref{eq:markedthroughput}.

\paragraph{Failure lists.} Within the search-chain approximation, for a ready target without memory and with $p=1$, the success probability per entry without cancellation lies between
\begin{equation}
 L_{\rm s}^{0}=\frac{p\mu}{\mu+\gamma}\prod_{j=0}^{k-1}\frac{a_j}{a_j+\mu+\gamma}
 \quad\text{and}\quad
  L_{\rm s}^{\infty}=\frac{p\mu}{\mu+\gamma}\prod_{j=0}^{k-1}\frac{a_j}{a_j+\gamma}.
 \label{eq:negknowledge}
\end{equation}
These are the values without lists and with every premature candidate suppressed. While a list suppresses candidates, the rate of failed exits from a search phase drops from $\mu+\gamma$ to $\gamma$. Without memory and with $p=1$, no list contains a full premise set, so the final candidate is never suppressed. Each search phase is passed with a probability between $a_j/(a_j+\mu+\gamma)$ and $a_j/(a_j+\gamma)$. Together these prove the bounds. With memory or $p<1$, a list can delay the final candidate, and the lower bound can fail.

\paragraph{Dilution and directed search.} For $\omega=0$ and $j_0=0$, $a_j=\nu_{\rm s}(k-j)/U$ with $U$ of the order of $M$. Each factor of Eq.~\eqref{eq:searchtransform} is then of order $1/M$, so $L_{\rm s}(0)=\Theta(M^{-k})$. The mean attempt duration tends to $1/(\mu+\gamma)$. For fixed $\omega>0$, $a_j\geq\omega\nu_{\rm s}$ and each factor increases with $a_j$, so
\begin{equation}
 L_{\rm s}(0)\geq\frac{p\mu}{\mu+\gamma}
    \Bigl(\frac{\omega\nu_{\rm s}}{\omega\nu_{\rm s}+\mu+\gamma}\Bigr)^k.
 \label{eq:directedbound}
\end{equation}
Success and mean duration then tend to positive limits as $M\to\infty$.

\paragraph{Growth laws.} Suppose ready questions remain a constant positive fraction, cancellations and memory transients are negligible, and a deterministic count closure is justified. If the growth rate per agent is $a x^{-d}$ with fixed $a>0$ and $d\geq0$, integration gives $x^{d+1}=M(0)^{d+1}+(d+1)aNt$. This is Eq.~\eqref{eq:knowledgegrowth} once new results far outnumber the seeds. For blind search with $j_0=0$, $d=k$ and
\begin{equation}
 x(t)^{k+1}=M(0)^{k+1}+(k+1)aNt.
 \label{eq:blindgrowth}
\end{equation}
Directed search gives instead $d=0$ and linear growth before structural depletion. Both cases need sustained supply and a separation between phase relaxation and record growth. With $j_0$ premises held at entry, $L_{\rm s}(0)=\Theta(M^{-(k-j_0)})$. Knowledge held at entry that is uniform and independent of the target leaves $j_0=0$ dominant for large records and changes only the prefactor. Knowledge held at entry that is correlated with the target changes the exponent to $1/(k-j_0+1)$. Failure lists move the rates between the bounds of Eq.~\eqref{eq:negknowledge}.

\subsection{Races and crowding on one question}
\label{app:raceproof}\label{app:crowdingproof}
\paragraph{An exact same-question race.} Let $m$ agents start together on one question. Each needs $n$ independent exponential phases of rates $r_1,\dots,r_n$. There are no failures, restarts or exchange of knowledge. As $m\to\infty$, the first completion time $T_{(1)}$ and the total agent time $B_m$ satisfy
\begin{equation}
 \E[T_{(1)}]\sim\Gamma(1+1/n)
       \left(\frac{n!}{m\prod_{\ell=1}^n r_\ell}\right)^{1/n},
 \qquad \E[B_m]=m\,\E[T_{(1)}].
 \label{eq:phaserace}
\end{equation}
To see this, write $T=\sum_\ell E_\ell$ with independent $E_\ell\sim\mathrm{Exp}(r_\ell)$. Then $F_T(t)=ct^n+O(t^{n+1})$ with $c=\prod_\ell r_\ell/n!$, so $\Pr(T_{(1)}>b_mx)\to e^{-x^n}$ for $b_m=(cm)^{-1/n}$. A tail bound and dominated convergence give the mean \citep{lawley2020network}, and $B_m=mT_{(1)}$ pathwise. For $n>1$ the first completion time falls as $m^{-1/n}$ while the total agent time grows as $m^{(n-1)/n}$. For $n=1$ the total agent time is constant.

\paragraph{Crowding: sublinear growth.} Let $n$ be the smallest number of phases a research action passes through, from an initial phase to the exit toward a result. For a phase-type distribution with sub-generator $Q$, initial phase distribution $\beta$ and success exit rates $s$, the numbers $\beta Q^js$ vanish for $j<n-1$ and $\beta Q^{n-1}s>0$. Two consequences follow. For small $t$, $\Pr(T\leq t,J=\mathrm{result})=\int_0^t\beta e^{Qu}s\,\dd u =\beta Q^{n-1}s\,t^n/n!+O(t^{n+1})$, so $n$ is the slope of this curve on a log-log plot at short times. For large $\kappa$, $L_{\rm s}(\kappa)=\beta(\kappa\mathbf I-Q)^{-1}s =\sum_{j\geq0}\beta Q^js\,\kappa^{-j-1}=A\kappa^{-n}+O(\kappa^{-n-1})$ with $A=\beta Q^{n-1}s$, and $\tau_{\rm R}(\kappa)=\kappa^{-1}+O(\kappa^{-2})$. For the chain of Appendix~\ref{app:searchproof} with $j_0=0$, $n=k+1$ and $A=p\mu\prod_ja_j$.

Now let every agent research ready questions ($\alpha=0$, $\rho=1$) with $N\gg M_{\rm ready}$, so that $\kappa$ exceeds every transition rate of the phase-type distribution. The mean action duration then shrinks to $\bar\tau\simeq \tau_{\rm R}(\kappa)\simeq1/\kappa$, each question receives entries at rate $N\kappa/M_{\rm ready}$, and each entry succeeds with probability $A\kappa^{-n}$, yielding $W(Z\to Z^{+q})\simeq NA\kappa^{1-n}/M_{\rm ready}$. Equating the cancellation rate of an agent to the success rate of competitors on its question, $\kappa\simeq W(Z\to Z^{+q})$, gives $\kappa=(NA/M_{\rm ready})^{1/n}$ and
\begin{equation}
 \lambda=M_{\rm ready}\kappa=(NA)^{1/n}M_{\rm ready}^{\,(n-1)/n},\qquad
 \frac{N}{\lambda}\propto N^{(n-1)/n},
 \label{eq:crowdingproof}
\end{equation}
within this homogeneous stationary closure. The exponent agrees with the exact race above, where the first of $m$ fresh agents completes in a time of order $m^{-1/n}$. The mean action duration may also contain time that cancellation cannot shorten, namely posing or research on questions that are not ready. Then $\bar\tau$ tends to a positive constant as $\kappa$ grows, and the same argument gives $\lambda\propto N^{1/(n+1)}$ beyond a second crossover.

\paragraph{Keeping phases and allowing agents to enter at different times.} Consider a Poisson-entry model with fixed phase-type distributions, no positive minimum duration and no time spent away from ready research. Each agent follows the full phase-type distribution after entering a question. Its cumulative success curve is $G(t)=\int_0^t\beta e^{Qu}s\,\dd u\sim ct^n$, with $c=A/n!$. Approximate the initial batch by a Poisson count of mean $m_0$, and later entries by an independent Poisson process of rate $a$. The probability that the question is still open at time $t$ is then
\begin{equation}
 S(t)=\exp\left[-m_0G(t)-a\int_0^tG(u)\,\dd u\right].
 \label{eq:phasearrivalscaling}
\end{equation}
This retains the ages of the attempts without replacing them by a stationary success rate. For exactly $m_0$ initial agents, the first factor would instead be $[1-G(t)]^{m_0}$. The Poisson description approximates the entries of a fixed number of agents and is not their exact projection.

With $m_0=0$, the short-time form is $S(t)\simeq\exp[-ac t^{n+1}/(n+1)]$. The lifetime $U$ of the question therefore has a scale $\ell=[(n+1)/(ac)]^{1/(n+1)}$, with $\E[U]\propto\ell$ and $\E[U^2]\propto\ell^2$. At a high entry rate almost all entering agents stay until the first result, so the mean number present over a question's life is, to leading order,
\[
 m\simeq\frac{a\E[U^2]}{2\E[U]}\propto a\ell.
\]
When a fixed number of agents all stay busy on a fixed pool of equally difficult ready questions, $m=N/M_{\rm ready}$. Eliminating $a$ gives
\begin{equation}
 \E[U]\propto(cm)^{-1/n},\qquad
 \lambda=\frac{M_{\rm ready}}{\E[U]}
 \propto N^{1/n}M_{\rm ready}^{(n-1)/n}.
 \label{eq:phasekeptcrowding}
\end{equation}
An initial batch with $m_0$ proportional to $m$ adds a term $m_0ct^n$ to the exponent of $S(t)$ and preserves this scaling, while changing its coefficient. Thus keeping the phases and entry times can change the coefficient of the lifetime without changing the exponent in $N$. For a fixed number $L$ of results with the same entry rule, the mean completion time scales as $N^{-1/n}$ and total agent time as $N^{(n-1)/n}$. This does not establish the same law for evolving pools or dependencies, and a positive minimum duration cuts off the short-time form.

If entries are instead imposed externally with $a\propto N$ and no initial batch, then $\E[U]\propto N^{-1/(n+1)}$. That is a different entry protocol: the exponent cannot be inferred from keeping the phases alone. Appendix~\ref{app:corridor} tests the Poisson-entry model for a fixed number of agents in a synthetic world.

\subsection{Pool balance across difficulty: the fixed-pool and free-growth regimes}
\label{app:poolbalance}
This subsection connects posing and research across question classes $\xi$, bringing the fixed-pool regime ($\alpha=0$) and the free-growth regime ($\alpha>0$) into a single balance equation. Let $y(\xi,t)$ denote the number of public open questions in question class $\xi$, so that $M_{\rm open}(t)=\int y(\xi,t)\,\dd\xi$. Each class $\xi$ has its own phase-type distribution $(\beta_\xi,Q_\xi,s_\xi)$ with cumulative success curve $G_\xi(t)=\Pr(T\le t,J=\mathrm{result}\mid\xi)$, survival function $R_\xi(t)=\Pr(T>t\mid\xi)$, uncanceled success probability $q_{{\rm s},\xi}=L_{\rm s}(\xi;0)=G_\xi(\infty)$, and mean duration $\tau_\xi(0)$. Suppose agents choose open questions uniformly, posing draws new questions from a stationary difficulty distribution $\varphi(\xi)$, and each entry has success probability $L_{\rm s}(\xi;\cdot)$. Holding $\varphi(\xi)$ fixed over the window of interest requires either $|V_t|\ll|V^\star|$ or an unbounded statement space, together with a record that changes little over that window. The pool of open questions then evolves according to
\[
 \frac{\partial y(\xi,t)}{\partial t}
  =\frac{N\alpha b}{\bar\tau(t)}\,\varphi(\xi)
   -\frac{N(1-\alpha)}{\bar\tau(t)\,M_{\rm open}(t)}\,L_{\rm s}(\xi;\cdot)\,y(\xi,t),
\]
where $\bar\tau(t)=\alpha\tau_{\rm pose}+(1-\alpha)\int [y(\xi,t)/M_{\rm open}(t)]\,\tau_\xi(\cdot)\,\dd\xi$. Here $L_{\rm s}(\xi;\cdot)$ and $\tau_\xi(\cdot)$ are taken at the cancellation rate $\kappa_\xi(t)$ of the class. The equation assumes that each question keeps its class while it is open, that each result settles only its target, and that $M_{\rm open}\gg1$.

\paragraph{Fixed-pool regime ($\alpha=0$).} Without posing or cancellation, integrating over the cumulative entries per open question gives
\[
 y(\xi,t)=y(\xi,0)\exp\!\left(-L_{\rm s}(\xi;0)\int_0^t\frac{N}{\bar\tau(s)\,M_{\rm open}(s)}\,\dd s\right).
\]
Easier classes vanish exponentially faster than harder ones. The remaining pool therefore shifts toward small $L_{\rm s}(\xi;0)$, recovering the late-stage hardening (easier questions disappearing as harder ones accumulate) analyzed in Eq.~\eqref{eq:quenchedjensen} and Appendix~\ref{app:quenched}.

\paragraph{Free-growth regime without cancellation ($\alpha>0$, $\kappa\to 0$).} For a nonempty pool, the composition $f(\xi)=y(\xi)/M_{\rm open}$ evolves independently of $\bar\tau$ in the rescaled time $\dd u=N\,\dd t/(\bar\tau M_{\rm open})$. In physical time, $\bar\tau$ sets the pace of this evolution. A stationary composition satisfies
\[
 f(\xi)=\frac{\alpha b\,\varphi(\xi)}{\zeta+(1-\alpha)L_{\rm s}(\xi;0)},
\]
where the net pool growth per action $\zeta=\alpha b-(1-\alpha)\langle L_{\rm s}\rangle$ (with $\langle L_{\rm s}\rangle=\int f(\xi)L_{\rm s}(\xi;0)\,\dd\xi$ the mean over the open pool) is fixed by the normalization $\int f(\xi)\,\dd\xi=1$. Let $H_{\rm s}=\bigl(\int \varphi(\xi)/L_{\rm s}(\xi;0)\,\dd\xi\bigr)^{-1}$ be the harmonic mean of $L_{\rm s}(\xi;0)$ under $\varphi$. This balance separates three behaviors. First, the pool stays bounded if and only if $\alpha b\le(1-\alpha)H_{\rm s}$, or $\alpha\le\alpha_c=H_{\rm s}/(b+H_{\rm s})$; whenever difficulty varies across classes, $\alpha_c$ lies strictly below the homogeneous threshold $\alpha^*$ of Eq.~\eqref{eq:supplylimit} evaluated with $f_{\rm solv}=1$ at the arithmetic mean $\int\varphi(\xi)L_{\rm s}(\xi;0)\,\dd\xi$ over new questions. Second, above $\alpha_c$, $M_{\rm open}$ grows linearly ($\zeta>0$) and $f(\xi)$ tilts toward harder classes. For a pool starting with the composition $\varphi$ of new questions (for example, an empty pool), $\langle L_{\rm s}\rangle$ drops from that arithmetic mean to a steady value between $H_{\rm s}$ and the mean; if harder classes also take longer ($\tau_\xi$), both lower $\langle L_{\rm s}\rangle$ and larger $\bar\tau$ reduce the growth rate per agent $\lambda/N=(1-\alpha)\langle L_{\rm s}\rangle/\bar\tau$. Third, if a positive fraction $p_0$ of posed questions is unsolvable ($L_{\rm s}=0$), then $H_{\rm s}=0$: the pool always expands, and as $\alpha\to 0^+$ the unsolvable share $f_0=\alpha b p_0/\zeta$ approaches $1$, clogging a pool under uniform target choice unless unsolvable questions are filtered or deprioritized. Numerical integration and integer-count stochastic simulations of six multi-class test cases confirm these predictions: the pool stays bounded in both cases below $\alpha_c$, and in all four cases above $\alpha_c$ the steady composition agrees within $0.002$.

\paragraph{Free-growth regime with cancellation ($\alpha<\alpha_c$, self-regulated crowding).} When $\alpha<\alpha_c$ (with $H_{\rm s}>0$) and cancellation is active, a shrinking pool does not empty at large $N$: crowding lowers the success probability per entry and stabilizes $M_{\rm open}^*\propto N$. Because each newly posed question starts unoccupied and its settlement rate rises from zero as agents enter, the stationary independent cancellation of Eq.~\eqref{eq:jumprates} underestimates $M_{\rm open}^*/N$ by $25\%$--$43\%$ in seven test scenarios with $0.2\le\alpha/\alpha_c\le0.6$. The bias vanishes as $\alpha\to\alpha_c$. Instead, we apply the Poisson-entry model of Eq.~\eqref{eq:phasearrivalscaling} with $m_0=0$ and uniform Poisson entry rate $a=N(1-\alpha)/(\bar\tau M_{\rm open}^*)$. This gives the question survival $S_\xi(t)$, mean lifetime $\E[U_\xi(a)]$, and mean per-entry occupation time $\tau^{\rm race}_{{\rm R},\xi}(a)$ as
\[
\begin{gathered}
 S_\xi(t)=\exp\!\Bigl(-a\int_0^t G_\xi(s)\,\dd s\Bigr),\qquad
 \E[U_\xi(a)]=\int_0^\infty S_\xi(t)\,\dd t,\\
 \tau^{\rm race}_{{\rm R},\xi}(a)=\frac{1}{\E[U_\xi(a)]}\int_0^\infty S_\xi(t)\Bigl(\int_0^t R_\xi(s)\,\dd s\Bigr)\,\dd t.
\end{gathered}
\]
By Little's law, $y(\xi)=\frac{N\alpha b}{\bar\tau}\varphi(\xi)\E[U_\xi(a)]$. Summing over $\xi$ eliminates $N/\bar\tau$ and gives a single scalar equation for $a^*$:
\[
 \int \varphi(\xi)\,a^*\E[U_\xi(a^*)]\,\dd\xi=\frac{1-\alpha}{\alpha b}.
\]
Using the probability density $-S_\xi'(t)=aG_\xi(t)S_\xi(t)$ of $U_\xi(a)$, we obtain $a\E[U_\xi(a)]=\E[1/G_\xi(U_\xi(a))]$, which is strictly increasing in $a$ with limit $1/q_{{\rm s},\xi}$ as $a\to 0^+$. A unique root $a^*>0$ therefore exists if and only if $\alpha<\alpha_c$. It determines the steady composition $f(\xi)\propto\varphi(\xi)\E[U_\xi(a^*)]$, the mean action duration $\bar\tau=\alpha\tau_{\rm pose}+(1-\alpha)\int f(\xi)\tau^{\rm race}_{{\rm R},\xi}(a^*)\,\dd\xi$, and the pool size $M_{\rm open}^*/N=(1-\alpha)/(\bar\tau a^*)$ in the limit of many agents. In the simulations below, $M_{\rm open}/N$ lies above this limit at finite $N$. The excess is consistent with a $1/N$ correction at large $N$ and is larger at small $N$, where the pool occasionally empties and agents fall back to posing. Continuous-time multi-agent simulations across a homogeneous scenario and three heterogeneous scenarios (varying step counts $n=1$ and $4$, varying $q_{\rm s}$ and $\tau$, and three classes with competing give-up exits) match the predictions of the Poisson-entry model for $\lambda/N$ within $0.2\%$ at $N=512$. At the same $N$, $M_{\rm open}^*/N$ lies $0.3\%$--$1.0\%$ above its prediction in the heterogeneous scenarios, and this excess vanishes when extrapolated to $N\to\infty$. This confirms the large bias of stationary independent cancellation.
\section{Experiments}
\label{app:validationdetails}
\subsection{Single-agent experiments}
\label{app:actionlawexperiments}
This subsection gives the settings and results summarized in Section~\ref{sec:actionlawtests}. The agents were Claude Code with Haiku~4.5 and with Sonnet~5, Codex with gpt-5.5 at low reasoning effort, and the NewtonBench agent \citep{zheng2025newtonbench} with both Claude models.

We test three domains. First, we use the $55$ named lemmas of the Natural Number Game \citep{nng4} in Lean, with a knowledge base of $C=8$ lemmas containing either the needed premises or only distractors. Second, we use the Equational Theories Project (ETP) \citep{bolan2025equational}, where each target is a true or false implication between two equational laws. Third, we use NewtonBench, which asks the agent to recover a hidden physical law at three levels of difficulty.

\begin{figure}[t]
\centering
\includegraphics[width=0.85\linewidth]{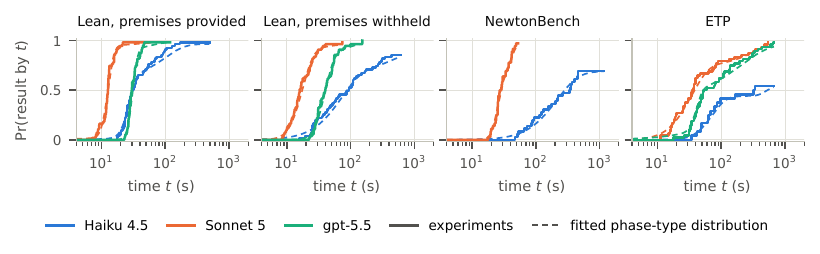}
\caption{The attempts of Figure~\ref{fig:actionlawtasks}: fraction ended with a result by time $t$, on a logarithmic time axis. The curves level off at the success probability $q_{\rm s}$. The gap to one is the fraction that ended without a result. Solid lines are the experiments, dashed lines the fitted hyper-Erlang distributions.}
\label{fig:actionlawtasksresults}
\end{figure}

An action ends at the first verified proof on Lean, at the first verified proof or refutation on ETP, or at the agent's last turn on NewtonBench. It can also terminate upon hitting the agent's built-in step or turn cap, which counts as a failed exit. Outcomes are confirmed by re-running verification. On Lean, Claude Code with Haiku and Codex each ran twice, and Claude Code with Sonnet ran once. On NewtonBench, the NewtonBench agent ran twice with Haiku and once with Sonnet. On ETP, Claude Code attempted $24$ implications with Haiku and $48$ with Sonnet, and Codex attempted the same $48$. Figures~\ref{fig:actionlawtasks} and~\ref{fig:actionlawtasksresults} show the first run of each agent.

We fit within the hyper-Erlang subclass. Its members are mixtures of Erlang branches, each ending in a result with its own probability. Parameters are fitted by EM \citep{asmussen1996,thummler2006}, and the number of phases per branch is chosen by five-fold held-out likelihood. Duration and outcome are fitted jointly, since the success probability per entry depends on how the outcome varies with the duration. \label{app:fittingtests}We examine how well the fitted distributions reproduce the joint statistics of duration and outcome, how they vary with the declared inputs, and how consistent they are across repeated runs.

Every fitted distribution lies within the $95\%$ sampling band (Dvoretzky--Kiefer--Wolfowitz) of the empirical distributions \citep{massart1990}. Each has two Erlang branches. A single exponential phase is worse by $0.3$ to $1.1$ in held-out log-likelihood per action.

The distribution shape depends on both the agent and the domain. We measure it by the squared coefficient of variation $c_v^2=\mathrm{Var}\,T/\E[T]^2$, which equals $1$ for an exponential distribution. On the same Lean lemmas, Codex and Claude Code with Sonnet are regular ($c_v^2$ from $0.16$ to $0.33$), while Claude Code with Haiku is irregular ($c_v^2$ from $1.0$ to $1.6$). With Sonnet, the NewtonBench agent is nearly deterministic ($c_v^2=0.09$), while Claude Code on ETP is irregular ($c_v^2=1.9$).

The premise condition moves the distribution as expected. Without the premises, Claude Code with Haiku succeeds with probability $0.85$ instead of $0.98$, and its mean duration rises from $53$ to $161$~s. Sonnet slows from $14$ to $20$~s and Codex from $33$ to $46$~s, and both still succeed almost always.

A phase-type distribution has no strict minimum duration, so $t_{\min}$ is read from the data. The step count $n$ cannot be resolved with tens of attempts.

\begin{figure}[t]
\centering
\includegraphics[width=0.8\linewidth]{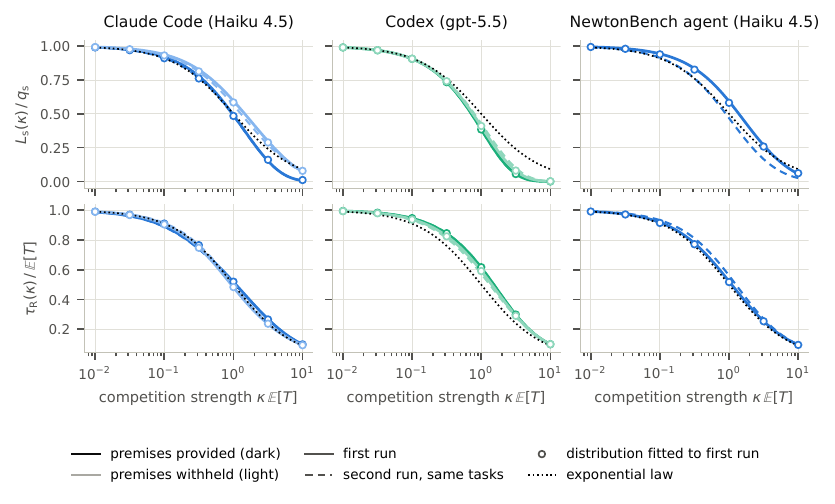}
\caption{The two functionals of Eq.~\eqref{eq:lawfunctionals} through which the coarse-grained dynamics depends on the phase-type distribution. Top: success probability per entry relative to the uncanceled success probability, $L_{\rm s}(\kappa)/q_{\rm s}$. Bottom: mean time on the question until completion or cancellation relative to mean duration, $\tau_{\rm R}(\kappa)/\E[T]$. Lines show the two empirical runs, circles show the hyper-Erlang distribution fitted to the first run, and the dotted curve $1/(1+\kappa\,\E[T])$ gives the curve for an exponential duration independent of outcome.}
\label{fig:actionlawcompetition}
\end{figure}

Figure~\ref{fig:actionlawcompetition} compares the two functionals of Eq.~\eqref{eq:lawfunctionals} for the agents that ran twice. On Lean, a paired permutation test over $\kappa\,\E[T]\in[0.01,10]$ finds no difference between the runs ($p>0.06$). The distribution fitted to the first run is within $0.03$ of either run in $L_{\rm s}/q_{\rm s}$ and $\tau_{\rm R}/\E[T]$. On NewtonBench, the agent running Haiku succeeded on $25$ of $36$ questions in the first run and $31$ in the second (paired sign test, $p=0.070$). The two runs differed in $L_{\rm s}(\kappa)/q_{\rm s}$ (paired permutation test, $p=0.008$).

\subsection{Scaling experiments}
\label{app:scalingexperiments}
This subsection gives the setting of the registered ETP campaigns summarized in Section~\ref{sec:scalingtests}; campaigns up to $N=256$ are in Appendix~\ref{app:etplarge}. The test world, the ETP world of the main text, has $40$ equational laws and $1560$ implications, of which $439$ are open at the start ($135$ true and $304$ false). The test world was generated only after the prediction code, experimental protocol, and initial calibration data (from a separate development world) were frozen with SHA-256 file hashes. On this test world, Claude Code with Sonnet~5 ran four campaigns at each of $N=1$, $4$, and $8$. The four $N=1$ campaigns provided the test-world single-agent calibration, and the resulting predictions for $N=4$ and $8$ were likewise hashed and recorded before any multi-agent campaign began. The measured $T_{90}$ values at $N=4$ and $8$ fell inside their registered $90\%$ prediction intervals ($31\%$ and $4\%$ above exact $1/N$ collapse in total agent time). However, the registered primary test failed: it checked whether the four-campaign means of four observables ($T_{50}$, $T_{90}$, share canceled on the same question, and share canceled by cascade) at $N=4$ and $N=8$ fell inside their $90\%$ prediction intervals, requiring at least $6$ of $8$ checks to pass. Only $5$ of $8$ passed (under both the development-world and test-world $N=1$ calibrations). In two of the three failed checks, fewer attempts were canceled than predicted. With four campaigns per $N$, the design resolves departures from the $1/N$ collapse only to about $\pm30\%$.

The three checks outside their intervals are listed in Table~\ref{tab:failedchecks}. The first lies $0.001$ below its interval, while the cause of the other two remains unclear. Because the scheduler assigns each target uniformly at random among open questions, agents do not choose their own targets. We compared the number of attempts started on an already-occupied question against the expectation from the recorded occupancy at each start: at $N=4$, $36$ of $294$ starts fell on occupied questions ($36.6\pm4.1$ expected), whereas at $N=8$, $68$ of $380$ did ($81.3\pm5.5$ expected, $2.4$ standard deviations below). This shortfall aligns with the low same-question cancellation share at $N=8$, but cannot explain the short $T_{50}$ at $N=8$: none of the $57$ attempts started before $T_{50}$ in the four $N=8$ campaigns landed on an occupied question, against $0.7$ expected.

\begin{table}[!tbp]
\centering
\caption{Registered checks of the campaigns with $N=4$ and $8$ that fell outside their $90\%$ intervals.}
\label{tab:failedchecks}
\begin{tabular}{lrr}
\toprule
Check & Observed & Registered interval\\
\midrule
Share canceled by cascade, $N=4$ & $0.068$ & $[0.069,\,0.123]$\\
$T_{50}$ (s), $N=8$ & $38$ & $[44,\,91]$\\
Share canceled on the same question, $N=8$ & $0.153$ & $[0.191,\,0.251]$\\
\bottomrule
\end{tabular}
\end{table}

\subsection{ETP with up to 256 agents}
\label{app:etplarge}
The ETP campaigns of Figure~\ref{fig:etpscaling} use the test world of Appendix~\ref{app:scalingexperiments}: the four campaigns at each of $N=1, 4, 8$ described there, plus one further campaign at each of $N=16, 64, 128, 256$. Campaigns with $N\geq16$ were run as a discrete-event replay in virtual time with $16$ Claude Code processes. An attempt reads the record only when it starts, so it can be run whenever the record at its start is fixed. Results are applied in the order of their virtual times. The replay represents a simultaneous campaign provided that attempt durations and outcomes do not depend on server load. A second pass over the logs checks every attempt. For $N=16,64,128,256$, the median one-minute host load average sampled around process launches was $17.7$, $64.7$, $14.6$ and $129.0$, respectively. Agents started $2$~s apart for $N\leq8$ and together otherwise. The phase-kept model starts all agents together. The change in the starting protocol and the variation in server load make it difficult to isolate the effect of group size near $N=16$.

Campaigns with $N\leq16$ ran to full settlement. Those with $N=64$ and $128$ stopped at $T_{90}$. The $N=256$ campaign was stopped manually just after $T_{90}$. The registered secondary check of cancellations at $N=256$ was dropped when the stopping rule changed because its forecast covered the full campaign.

We fit the shifted phase-type distributions to the attempts from the four campaigns with $N=1$. There are $164$ attempts on true questions and $78$ on false ones. For true questions the fit is a fixed delay of $7$~s followed by a chain of four phases. For false questions it is a fixed delay of $12$~s followed by three phases. The delay is set to $90\%$ of the earliest successful duration observed in these campaigns, rounded down to whole seconds. It is a modeling assumption, not an independently established minimum duration. The phase rates are fitted by maximum likelihood. The number of phases is chosen by the Akaike criterion among chains of up to five phases and mixtures of two chains. The prediction integrates the mean phase occupancies of the phase-kept model (Section~\ref{sec:closedmodel}). It draws the results as events on the world, at the rate given by these mean occupancies. The deductive closure of the world is computed exactly. Taking the rate from the mean occupancies is a mean-field approximation, not an exact projection of the microscopic process. For each $N$, $200$ runs give the median and the $90\%$ interval.

Table~\ref{tab:etpslopes} gives the least-squares slopes of $\ln T_L$ against $\ln N$, measured and for the phase-kept model. They are fitted between $N=1$ and $16$ and between $N=16$ and $256$. For $T_{50}$ and $T_{80}$, the slopes of the phase-kept model are close to the measured ones in both ranges.

\begin{table}[!tbp]
\centering
\caption{Least-squares slopes of $\ln T_L$ against $\ln N$ on the ETP world, measured and for the phase-kept model. The fits over $N=16$ to $256$ for $T_{50}$ and $T_{80}$ are the dash-dotted lines of Figure~\ref{fig:etpscaling}. Figure~\ref{fig:etpT90} shows $T_{90}$.}
\label{tab:etpslopes}
\begin{tabular}{lcccc}
\toprule
 & \multicolumn{2}{c}{$N=1$ to $16$} & \multicolumn{2}{c}{$N=16$ to $256$}\\
 & Measured & Model & Measured & Model\\
\midrule
$T_{50}$ & $-1.17$ & $-0.99$ & $-0.28$ & $-0.30$\\
$T_{80}$ & $-1.04$ & $-1.11$ & $-0.59$ & $-0.57$\\
$T_{90}$ & -- & -- & $-0.52$ & $-0.62$\\
\bottomrule
\end{tabular}
\end{table}

The zeroth-order model applies the stationary jump rates of Eq.~\eqref{eq:jumprates} separately to the true and false question classes on the same ETP implication hypergraph with exact deductive closure, including the fixed delay through the shifted phase-type functionals of Appendix~\ref{app:eventconventions} and solving for $\kappa_c$ self-consistently. It keeps slopes near $-1$ and gives $T_{50}=1.7$~s at $N=256$, shorter than the delay of either distribution (dashed lines in Figure~\ref{fig:etpscaling}).

Because the fixed delay ($7$~s for proofs, $12$~s for refutations) only summarizes the single-agent left tail, more agents sample earlier completions: in every campaign with $N\ge 16$, the $104$-question counterexample table appears between $7.1$ and $11.2$~s, earlier than $12$~s. By contrast, measured $T_{50}$ remains around $15$--$16$~s at $N=128$ and $256$. Nearly all results needed to reach $T_{50}$ come from the initial batch of $N$ attempts started at $t=0$. This holds for $9$ of $10$ results at $N=64$, for all $10$ at $N=128$ and $256$, and for every result up to $T_{50}$ in the repeated campaigns of Appendix~\ref{app:quenched}. The flattening of $T_{50}$ thus reflects the early order statistics of that first batch.

\begin{figure}[t]
\centering
\includegraphics[width=\linewidth]{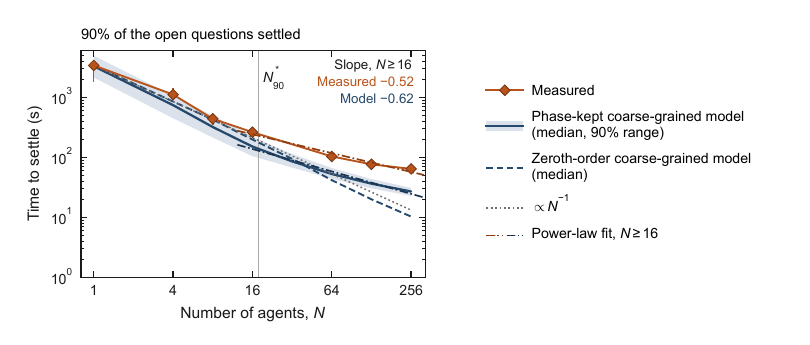}
\caption{Time to settle $90\%$ of the $439$ open questions of the ETP world against $N$, measured and with the zeroth-order and phase-kept models, as in Figure~\ref{fig:etpscaling}. The vertical line is $N^*_{90}$ of Eq.~\eqref{eq:competitiononset}.}
\label{fig:etpT90}
\end{figure}

The competition onset follows from Eq.~\eqref{eq:competitiononset}. In this world one result settles many questions through deductive closure. The first counterexample table of the campaign with $N=128$, for example, settled $104$ questions. The rate $r_L$ is therefore taken from the four campaigns with $N=1$ (Table~\ref{tab:etponset}). The fitted distributions give a mean attempt duration of $\E[T]=88$~s. Here the distributions of true and false questions are weighted by the attempts of one agent on each. This gives $N^*_{50}=12$, $N^*_{80}=19$ and $N^*_{90}=18$. These estimates are near the slowdown visible around $N=16$ in Figures~\ref{fig:etpscaling} and~\ref{fig:etpT90}. We did not fit a breakpoint to the measurements. The estimate $M_{\rm ready}/q_{\rm s}$, which counts one question per result, would be larger than $N^*_L$ at every level (Table~\ref{tab:etponset}).

The registered cancellation checks in Appendix~\ref{app:scalingexperiments} use the full campaigns. For the descriptive comparison across $N$, we count natural exits and cancellations by other agents through $T_{90}$ in each campaign. We include cancellations triggered by the event that first brings the settled fraction to $90\%$ or more. We exclude ongoing attempts and pool counts across campaigns at each $N$. The canceled share rises from $8\%$ at $N=4$ to $92\%$ at $N=256$.

\begin{table}[!tbp]
\centering
\caption{Competition onset on the ETP world. The top part uses the four campaigns with $N=1$. For each level $L$ it gives the time $T_L^{(1)}$ of one agent and the logarithm that enters $r_L$. The onset $N^*_L$ follows from Eq.~\eqref{eq:competitiononset} with $\E[T]=88$~s. In this world every open question can be proved or refuted directly from the laws, so we count every open question as ready. In the estimate $M_{\rm ready}/q_{\rm s}$, $M_{\rm ready}$ is therefore the number of open questions left at that level. The bottom part gives the fraction of attempts ending by $T_{90}$ that were canceled by other agents. Its last row gives the median of the same fraction over $200$ runs of the phase-kept model.}
\label{tab:etponset}
\begin{tabular}{lcccc}
\toprule
Level $L$ & $T_L^{(1)}$ (s) & Logarithm in $r_L$ & $N^*_L$ & $M_{\rm ready}/q_{\rm s}$\\
\midrule
$50\%$ & $647$ & $\ln2$ & $12$ & $225$\\
$80\%$ & $2555$ & $\ln5$ & $19$ & $90$\\
$90\%$ & $3390$ & $\ln10$ & $18$ & $45$\\
\bottomrule
\end{tabular}

\vspace{6pt}
\begin{tabular}{lcccccc}
\toprule
$N$ & $4$ & $8$ & $16$ & $64$ & $128$ & $256$\\
\midrule
Canceled / ended & $15/181$ & $57/211$ & $17/62$ & $111/158$ & $251/296$ & $523/570$\\
Share of canceled attempts & $8\%$ & $27\%$ & $27\%$ & $70\%$ & $85\%$ & $92\%$\\
Phase-kept model & $14\%$ & $27\%$ & $46\%$ & $78\%$ & $89\%$ & $94\%$\\
\bottomrule
\end{tabular}
\end{table}

\begin{figure}[t]
\centering
\includegraphics[width=0.55\linewidth]{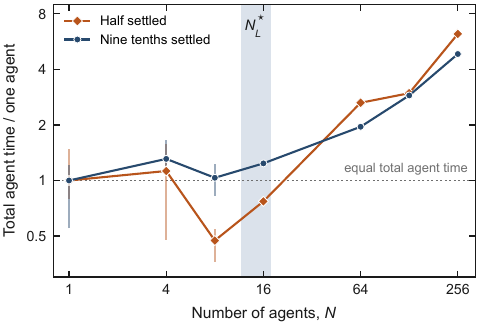}
\caption{Total agent time of $N$ agents relative to the time one agent needs, $\Psi_L(N)=N\,T_L/T_L^{(1)}$, on the ETP world for $L=50\%$ and $90\%$. Points are measured: the mean of four campaigns, with their range, for $N\leq8$ and one campaign for larger $N$. The dashed line $\Psi=1$ marks equal total agent time. The shaded band spans $N^*_{50}=12$ to $N^*_{90}=18$ of Eq.~\eqref{eq:competitiononset}, computed from the campaigns with $N=1$.}
\label{fig:etptradeoff}
\end{figure}

\textbf{Time against total agent time.}\label{app:tradeoff} Let $\Psi_L(N)=N\,T_L/T_L^{(1)}$ be the nominal total agent time relative to one agent, counting all $N$ slots from the start. At $\Psi_L=1$ the total agent times are equal even if some work is duplicated. Figure~\ref{fig:etptradeoff} shows the measured values for $L=50\%$ and $90\%$. Up to $N=16$, $\Psi_{50}$ and $\Psi_{90}$ lie between $0.47$ and $1.31$. Beyond $N^*_L$, $\Psi$ grows with $N$. At $N=256$, $\Psi_{50}=6.2$ and $\Psi_{90}=4.9$. Suppose that one unit of waiting time costs as much as $r$ agents working for the same time. The total cost is then proportional to $(N+r)\,T_L$. For $r$ between $1$ and $10$, the measured $N$ with the lowest cost is $8$ to $16$; for $r\geq 100$, it is $64$ to $256$.

Before the campaigns with $N\geq16$, we registered predictions of the empirical-duration simulator of Appendix~\ref{app:baselines}. The registered primary check required $T_{90}$ at $N=256$ to lie inside the predicted $90\%$ interval of $25.4$ to $34.5$~s and above the $95$th percentile of the $1/N$ prediction ($23.3$~s); it failed, with $64.2$~s measured. Among the other timing checks, $T_{90}$ at $N=16$ passed, whereas $T_{90}$ at $N=64$ and $128$ and its slope from $N=16$ to $256$ failed. The measured $T_{90}$ also exceeds the median of the phase-kept model at every $N\geq4$, by a factor of $1.4$ to $1.5$ at $N=4$ and $8$ and $1.7$ to $2.4$ from $N=16$ on (Figure~\ref{fig:etpT90}).

\begin{figure}[t]
\centering
\includegraphics[width=\linewidth]{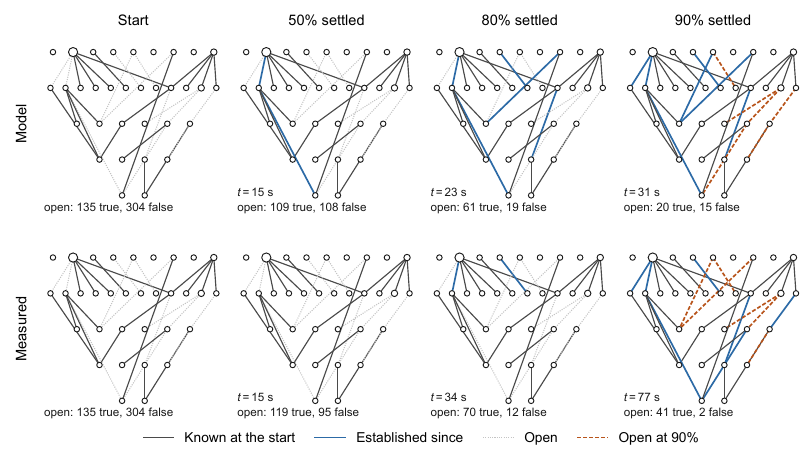}
\caption{The order of the laws of the ETP world filling in, for a run of the model (top) and the measured campaign (bottom), both with $N=128$. Nodes are laws, with laws that imply each other merged. Edges are the covering implications, with the stronger law above. The snapshots are taken at the start and when $50\%$, $80\%$ and $90\%$ of the open questions are settled. Each panel gives the time and the numbers of open true and false questions.}
\label{fig:etpnetwork}
\end{figure}

Figure~\ref{fig:etpnetwork} shows where the difference lies. At $90\%$, the measured campaign with $N=128$ leaves $41$ true and $2$ false questions open, compared with $20$ and $15$ in a run of the model. Those $41$ open true questions follow from $6$ of the $33$ covering (minimal direct) implications in the partial order of laws: once one of these $6$ is proved, deductive closure settles many others. Across the four single-agent campaigns ($41$ questions across $4$ campaigns, or $164$ cases), these $41$ open true questions were established by a direct proof in $55$ cases and settled indirectly through deductive closure in the remaining $109$. Direct attempts on them took a median of about $100$~s, compared with $38$~s across all true questions in these campaigns. The single-agent phase-type distribution therefore averages them with easier questions; as easy questions are settled, more attempts target the remaining hard questions, slowing progress toward $T_{90}$.

\subsection{Checks of the algebra}
\label{app:algebrachecks}
We checked the algebra numerically in two ways. First, we compared the two functionals of Eq.~\eqref{eq:lawfunctionals}, the growth rate of the renewal argument and the phase dynamics with direct finite-chain solutions. We also checked the two-branch example of Appendix~\ref{app:restartproof} and the race integral of Appendix~\ref{app:raceproof}. Second, we simulated the reference agent. The simulation reproduces Eq.~\eqref{eq:searchtransform}, the bounds of Eq.~\eqref{eq:negknowledge} and the growth rate per agent of Eq.~\eqref{eq:markedthroughput} within two percent.

The search-chain approximation errs by $4$ to $40\%$ when one attempt loads a sizable part of the record. When held premises are evicted, it overestimates success by $700\%$ at $C=4$ and by $2.5\%$ at $C=200$. With two agents per ready question, the cancellation rate exceeds $(N-1)\lambda/(NM_{\rm ready})$ by up to $14\%$.
\subsection{Crowding in a synthetic corridor world and on FrozenLake}
\label{app:corridor}
\begin{figure}[t]
\centering
\includegraphics[width=\linewidth]{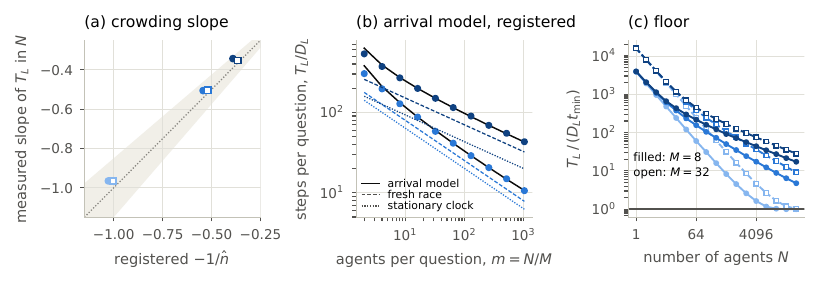}
\caption{Synthetic corridor world. (a)~Slope of $T_L$ in $N$ over the registered windows against the registered $-1/\hat n$, with $90\%$ intervals. The shaded band is the registered tolerance. Filled and open markers are two numbers of ready questions. (b)~Registered test of Eq.~\eqref{eq:arrivalclosure} on new worlds, for $n=2$ and $3$. The panel shows time per question against agents per question. Dots are campaigns. The black line is the Poisson-entry model, the dashed line the same-question race and the dotted line the stationary closure. (c)~$T_L$ relative to the sequential floor $D_L t_{\min}$ for $n=1,2,3$.}
\label{fig:corridorappendix}
\end{figure}

The crowding exponent $1/n$ needs a phase-type distribution whose cumulative success curve starts as $t^n$. Random explorers in Gymnasium lack this, because they can succeed at their first move. We therefore built a corridor world with the transition table of a one-row slippery FrozenLake-v1 map \citep{towers2024gymnasium}. Pushing right advances one tile with a small probability and otherwise leaves the agent in place. An attempt on a question $n$ tiles away is therefore a sum of $n$ geometric waits. Independent corridors fix the number of ready questions, attempts never fail, and all questions are alike. Before the multi-agent campaigns, we registered predictions from single-agent campaigns and the transition table. They are the $1/N$ collapse for $N\leq N^*/4$, the slope $-1/\hat n$ of $T_L$ in $N$, and the prefactors of the stationary closure (Eq.~\eqref{eq:crowdingproof}) and of the same-question race (Eq.~\eqref{eq:phaserace}). The measured slopes and the collapse of $N T_L^{(N)}/T_L^{(1)}$ plotted against $N/N^*$ met the registered criteria. As predicted, speedup remained nearly linear up to $N^*$ for $n=1$. For $n=2$ and $3$, the mean completion time at $N^*$ exceeded the linear prediction $T_L^{(1)}/N^*$. Only $n=1$ reaches the sequential floor, and both analytical prefactors underestimate $T_L$ (Figure~\ref{fig:corridorappendix}).

\paragraph{Entries into a question.} Under crowding a question lives about as long as one attempt. Its phase occupancies therefore need not relax before it is settled, and agents do not start together. Approximate the initial batch on a new question by a Poisson count of mean $m_0$, and subsequent entries by an independent Poisson process of rate $a$. Let $x(t)$ be the mean occupancies of Eq.~\eqref{eq:phasekept} for this one question, with $x(0)=m_0\beta$ and entry rate $a$. Independent agents then leave the question open after time $t$ with probability
\begin{equation}
\begin{gathered}
 S(t)=\exp\Bigl(-\int_0^t x(u)\,s\,\dd u\Bigr)
     =\exp\Bigl(-m_0\,G(t)-a\int_0^t G(u)\,\dd u\Bigr),\\
 G(t)=\Pr(T\le t,\ J=\mathrm{result}).
\end{gathered}
 \label{eq:arrivalclosure}
\end{equation}
For exactly $m_0$ initial agents, the first factor is $[1-G(t)]^{m_0}$. The exponential form above uses the Poisson approximation. In the corridor, with $M=M_{\rm ready}$ ready questions, $m_0$ is the mean share $1/M$ of the agents released by the previous question. The rate $a$ follows from Little's law: the mean number present over the life of a question equals $N/M$. No parameter is fitted. The model was registered for new corridor worlds before they were run. It predicts the time per question except when only a few agents work on a question, while the same-question race and the stationary closure underestimate it. All three give the exponent $-1/n$ (Figure~\ref{fig:corridorappendix}b).

The corridor world is built to satisfy the assumptions of Appendix~\ref{app:crowdingproof}, so it checks the closure numerically. It does not test $q_{\rm s}$, heterogeneous questions, time that cancellation cannot shorten, or whether $n$ can be measured for language-model agents.

\begin{figure}[t]
\centering
\includegraphics[width=\linewidth]{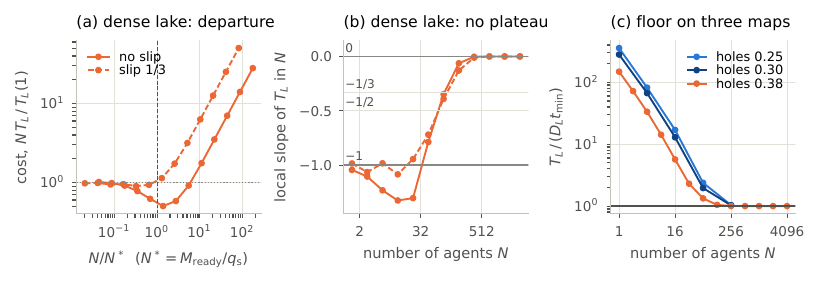}
\caption{FrozenLake with dense holes. (a)~Total agent time relative to one agent against $N/N^*$, without and with slip. (b)~Local slope of $T_L$ in $N$: from $-1$ to $0$, with no plateau at $-1/2$ or $-1/3$. (c)~$T_L$ relative to the sequential floor on three maps without slip. The two sparser maps are the earlier campaigns.}
\label{fig:lakesappendix}
\end{figure}

On standard FrozenLake maps with dense holes, with and without slip, an attempt can succeed at its first move. So $n$ is undefined, and no crowding law was predicted or observed. Beyond a few $N^*$ the time falls to the sequential floor $D_L t_{\min}$ computed from the map (Figure~\ref{fig:lakesappendix}). On the slippery lake the floor already limits the time near $N^*$, so the registered test that the onset scales as $1/q_{\rm s}$ failed there.

\subsection{Repeated campaigns and question-specific difficulty}
\label{app:quenched}
{
We ran one further campaign at each of $N=64$, $128$ and $256$ on the same test world, in virtual time as in Appendix~\ref{app:etplarge}. Under the same model identifier, the agent of these campaigns was about five times slower on single-agent attempts than in the original campaigns. The phase-type distribution was therefore refitted on four new campaigns with $N=1$, by the procedure of Appendix~\ref{app:etplarge}. The predictions of the phase-kept model were frozen with file hashes before the first multi-agent campaign. All three values of $T_{50}$ fall inside their $90\%$ intervals. The values of $T_{90}$ are $1.35$ to $2.35$ times the predicted medians, as in the original campaigns (Table~\ref{tab:finiteworld}).

One mechanism for this excess arises in the coarse-grained dynamics in the fixed-pool regime. In the zeroth-order model without closure cascades, Eq.~\eqref{eq:jumprates} gives the rate at which attempts on an open question $q$ settle it directly, $W_q=\lambda^{\rm in}L_{{\rm s},q}(\kappa_q)$ with $\lambda^{\rm in}=N(1-\alpha)/(\bar\tau M_{\rm open})$. The test world poses no new questions ($\alpha=0$), so $M_{\rm open}$ only decreases, and two effects appear late in a campaign. The first is crowding: fewer open questions receive more agents each. The second is hardening: if each question keeps its own phase-type distribution, the easy questions are settled first and the open ones are increasingly hard. A single phase-type distribution per question class has crowding but no hardening. For a fixed record, let $S_\xi(t)$ be the probability that a single attempt on a question of class $\xi$ has produced no result by time $t$. Draw $\xi$ from $\varphi$ and suppose that $n$ agents start simultaneously on the same question. Assume their attempts are independent given $\xi$. If only these attempts can settle the question, the probability that it remains open at time $t$ satisfies
\begin{equation}
 \int S_\xi(t)^n\,\varphi(\xi)\,\dd\xi\;\geq\;\Bigl(\int S_\xi(t)\,\varphi(\xi)\,\dd\xi\Bigr)^{n}
 \label{eq:quenchedjensen}
\end{equation}
by Jensen's inequality. The right side is the description by a single phase-type distribution, in which difficulty is redrawn at every attempt. The two sides agree for $n=1$. For fixed $t$, the ratio increases with $n$ when $S_\xi(t)$ varies across questions and its mean is positive. This mechanism is consistent with the larger delays observed as more agents compete for each remaining question (Table~\ref{tab:finiteworld}). In our ETP world, the hardest true questions also cluster under a few covering implications of the partial order of laws, so deductive closure cannot bypass them. Unlike the free-growth regime ($\alpha>0$), where newly posed questions continually replenish the pool, exhausting a fixed pool ($\alpha=0$) concentrates late-stage agents on the surviving hard tail.

To test this, we fit an auxiliary right-censored log-normal model for $\ln(T-t_0)$ ($t_0=7$~s), separate from the phase-type distribution. Each question $q$ of question class $c$ (true or false) carries a fixed log-duration random effect $u_q\sim\mathcal N(0,v_c^2)$ with within-class variance $v_c^2$, so larger $u_q$ indicates a slower, harder question; the model also controls for record size and a per-campaign log-duration speed offset. We estimate $u_q$ by marginal maximum likelihood on the $16$ campaigns of the original agent, treating canceled and unsuccessful attempts as right-censored. The overall speed offset and the rate of ending without a result are taken from the new agent's four $N=1$ campaigns. All inputs were fixed before the new multi-agent campaigns, and the predictions were computed afterwards. The mean absolute log error of $T_{90}$ falls from $0.64$ for the registered prediction to $0.24$, and two of the three campaigns fall inside the $90\%$ interval (Table~\ref{tab:quenchedT90}). With everything else equal but the difficulty redrawn at every attempt, the error of $T_{90}$ is $0.78$. The errors of $T_{50}$ and $T_{80}$ also fall when the difficulty is kept. In simulations with two independent copies of the world, $2N$ agents give the same times as $N$ agents on one copy. The excess therefore depends on the number of agents per question.
}

\begin{table}[!tbp]
\centering
\caption{Late stage of the ETP campaigns. Agents per question is $N$ divided by $43$, the number open at $T_{90}$ in each original campaign shown here. We use the same reference for the new campaigns. $P$ is the concordance probability that a true question still open at $T_{90}$ has a larger estimated difficulty $u_q$ (posterior mean from the other campaigns, or from the original agent's $16$ campaigns for the new agent) than one settled earlier ($P=0.5$ means no relation). Ratio is the measured $T_{90}$ over the median of the phase-kept model, taken from the runs shown in Figure~\ref{fig:etpT90} for the original campaigns and from Table~\ref{tab:quenchedT90} for the new agent.}
\label{tab:finiteworld}
\begin{tabular}{rrcc}
\toprule
$N$ & Agents per question & $P$, original / new & Ratio, original / new\\
\midrule
16 & 0.4 & 0.59 / -- & 1.74 / --\\
64 & 1.5 & 0.95 / 0.85 & 1.96 / 1.35\\
128 & 3.0 & 0.98 / 0.94 & 2.10 / 2.18\\
256 & 6.0 & 0.98 / 0.98 & 2.38 / 2.35\\
\bottomrule
\end{tabular}
\end{table}

\begin{table}[!tbp]
\centering
\caption{$T_{90}$ (s) of the new campaigns: measured, registered prediction of the phase-kept model, and prediction with question-specific difficulty. Predictions give the median and the $90\%$ interval of the runs of the model.}
\label{tab:quenchedT90}
\begin{tabular}{rrcc}
\toprule
$N$ & Measured & Registered prediction & Question-specific difficulty\\
\midrule
64 & 235.8 & 174.8 [133.7, 234.0] & 285.6 [199.8, 392.7]\\
128 & 246.1 & 113.0 [91.5, 141.8] & 192.0 [127.2, 246.2]\\
256 & 185.7 & 79.1 [68.2, 92.3] & 141.4 [103.1, 179.6]\\
\midrule
Mean absolute log error & & 0.64 & 0.24\\
\bottomrule
\end{tabular}
\end{table}

\subsection{Simple predictors}
\label{app:baselines}
{
The predictions registered for the original ETP campaigns used an empirical-duration simulator, which resamples the recorded single-agent attempts under the same interaction rules. When both are calibrated on the $242$ attempts of the four campaigns with $N=1$, the simulator and the phase-kept model agree. Both come closest to the measured slopes of $T_{50}$ and $T_{80}$. The ideal $1/N$ collapse, even with a fixed delay, gives slopes that are too steep (Table~\ref{tab:baselines}). The simulator follows every agent, so this agreement tests the second coarse-graining: replacing the agents by mean occupancies loses little. The remaining difference from the measurements lies in the description of single attempts (Appendix~\ref{app:quenched}). With fewer single-agent attempts, the simulator cannot produce durations shorter than the shortest one observed, so its $T_{50}$ at large $N$ rises. Calibrated on $30$ to $60$ attempts, its $T_{50}$ at $N=1024$ is $5\%$ to $7\%$ above its full-data value. For the phase-kept model the difference is less than $1\%$.

With cancellation turned off in the phase-kept model, the slopes over $N=16$ to $256$ change by at most $0.04$.
}

\begin{table}[!tbp]
\centering
\caption{Predictors using the same single-agent data, over $N=16$ to $256$. Error is the mean of $|\ln(\text{predicted}/\text{measured})|$. Slope is the least-squares slope of $\ln T_L$ against $\ln N$. The phase-kept model was rerun for this table. Its slopes differ from those of Appendix~\ref{app:etplarge} by at most $0.03$.}
\label{tab:baselines}
\begin{tabular}{lcc}
\toprule
Predictor & Error $T_{50}$ / $T_{80}$ / $T_{90}$ & Slope $T_{50}$ / $T_{80}$ / $T_{90}$\\
\midrule
Measured & -- & $-0.28$ / $-0.59$ / $-0.52$\\
Ideal $1/N$ collapse & 1.04 / 0.55 / 0.88 & $-1.00$ / $-1.00$ / $-1.00$\\
$1/N$ plus fixed delay & 0.23 / 0.19 / 0.56 & $-0.47$ / $-0.75$ / $-0.80$\\
Zeroth-order model & 1.25 / 0.79 / 1.09 & $-1.07$ / $-1.10$ / $-1.07$\\
Empirical-duration simulator & 0.15 / 0.25 / 0.64 & $-0.32$ / $-0.60$ / $-0.65$\\
Phase-kept model & 0.15 / 0.32 / 0.69 & $-0.31$ / $-0.60$ / $-0.65$\\
\bottomrule
\end{tabular}
\end{table}

\paragraph{Distinguishing the model from simple predictors.} In Table~\ref{tab:baselines}, ``$1/N$ plus fixed delay'' ($T_L^{(1)}/N + 12$~s) has a smaller mean absolute log error than the phase-kept model on $T_{80}$ ($0.19$ vs.\ $0.32$) and $T_{90}$ ($0.56$ vs.\ $0.69$) over $N\in[16,256]$. On these two completion times the simple predictor is the more accurate one. Both predictors underestimate $T_{90}$ at all four values of $N$. On $T_{80}$ the simple predictor lies above the measurement at $N=16$ and below it from $N=64$ on, because it falls too steeply. Its slopes are farther from the measured ones at all three levels (Table~\ref{tab:baselines}), and on $T_{50}$ its error is larger ($0.23$ vs.\ $0.15$). It also gives no prediction for quantities that arise from the interaction between agents, such as the share of canceled attempts (Table~\ref{tab:etponset}).
\end{document}